%% file: prd.tex
\documentclass[aps,prd,twocolumn,superscriptaddress,showpacs,amsmath,amssymb, 
nofootinbib,
]{revtex4-2}

\usepackage{overpic}
\usepackage[normalem]{ulem}

\input{./definitions}
\DeclareUnicodeCharacter{0306}{}

\begin{document}



\onecolumngrid
\begin{flushright}
\small
Belle II Preprint:         2026-026     \\                   
KEK Preprint:                 2026-23   \\
\end{flushright}
\vspace*{24pt}
\twocolumngrid

\title{
Measurement of $\sin2\phi_1$ in  $B^0 \to \psi K^0$ decays at Belle~II 
}
\input{./authors}

\begin{abstract}
\input{./abstract}
\end{abstract}

\maketitle


\input{./body}

\subsection*{Acknowledgements}
\input{acknowledgements-b2.tex}

\newpage
\bibliography{./references}

\end{document}

%% file: authors.tex
  \author{M.~Abumusabh\,\orcidlink{0009-0004-1031-5425}} 
  \author{I.~Adachi\,\orcidlink{0000-0003-2287-0173}} 
  \author{A.~Aggarwal\,\orcidlink{0000-0002-5623-3896}} 
  \author{H.~Ahmed\,\orcidlink{0000-0003-3976-7498}} 
  \author{Y.~Ahn\,\orcidlink{0000-0001-6820-0576}} 
  \author{H.~Aihara\,\orcidlink{0000-0002-1907-5964}} 
  \author{M.~Akdag\,\orcidlink{0009-0004-3728-1077}} 
  \author{N.~Akopov\,\orcidlink{0000-0002-4425-2096}} 
  \author{A.~Akram\,\orcidlink{0000-0003-0198-5852}} 
  \author{S.~Alghamdi\,\orcidlink{0000-0001-7609-112X}} 
% ...
\collaboration{The Belle II Collaboration}

%% file: abstract.tex
We present a measurement of the time-dependent \CP asymmetries
in $\PBzero\to\Ppsi\PKzero$ decays using a Belle~II data
sample collected at the $\PUpsilonFourS$ resonance between 2020 and 2024, and corresponding to an
integrated luminosity of \SI{493}{fb^{-1}}.
The analysis combines the
$\PBzero\to\PJpsi\PKshortzero$,
$\PBzero\to\psi(2S)\PKshortzero$, and
$\PBzero\to\PJpsi\PKlongzero$ decay modes in a simultaneous fit to the
decay-time distributions.
The measured values of the mixing-induced and direct \CP-violation parameters are
\begin{align*}
\sin2\phi_1 &= 0.735 \pm 0.023 \,(\mathrm{stat}) \pm 0.011 \,(\mathrm{syst}),\\
\CCP &= 0.004 \pm 0.016 \,(\mathrm{stat}) \pm 0.012\,(\mathrm{syst}).
\end{align*}

This measurement improves the combined Belle and Belle~II determination of $\sin2\phi_1$ to a precision comparable to that of individual measurements at the LHC.

%% file: body.tex
\newcommand{\prdcom}[1]{#1}


\section{Introduction}

In the Standard Model, \CP violation arises from an irreducible complex phase in the Cabibbo-Kobayashi-Maskawa (CKM) quark-mixing matrix~\cite{Kobayashi:1973fv}.
Measurements of \CP violation in \PB meson decays constrain the values of the CKM unitarity triangle angles, helping to probe for sources of \CP violation beyond the Standard Model.
In particular, the CKM unitarity triangle angle $\phi_1$,\footnote{This angle is also known as $\beta$.} defined as $\phi_1 \equiv \arg\left( -V_{cd} V_{cb}^* / V_{td} V_{tb}^* \right)$, is constrained through measurements of time-dependent \CP asymmetries in flavor-tagged $\PBzero\to(\Pcharm\APcharm)K^0$ decays, where $(c\bar c)$ denotes a charmonium state.
Precise measurements of $\phi_1$ have been performed by
CMS, LHCb, Belle, and BaBar \cite{CMS:2026pvm,LHCb:2023zcp,Belle:2012paq,BaBar:2009byl}.
The Belle~II collaboration measured $\phi_1$ using $\PBzero\to \PJpsi \PKshortzero$ decays with $\PKshortzero\to\Ppiplus\Ppiminus$,  reconstructed in a dataset collected between 2020 and 2022 and corresponding to a luminosity of \SI{362}{fb^{-1}}~\cite{Belle-II:2024lwr}.
Here, we report an improved measurement that includes an additional \SI{131}{fb^{-1}} collected in 2024, and additional decay modes, $\PBzero\to\PpsiTwoS \PKshortzero$, $\PBzero\to\PJpsi\PKshortzero$ with $\PKshortzero\to\Ppizero\Ppizero$, 
and $\PBzero\to \PJpsi\PKlongzero$. 
We refer to the reconstructed modes collectively as $\PBzero\to \Ppsi\PKzero$. The added modes and increased integrated luminosity improve the statistical precision on $\phi_1$, and the addition of the \CP-even $\PBzero\to \PJpsi\PKlongzero$ decay reduces systematic uncertainties on 
the direct \CP violation parameter.

At \PB factory experiments, \PBzero and \APBzero mesons are produced in pairs from $\APelectron\Pelectron$ collisions at the \FourS\, resonance.
Since their states are entangled, tagging the flavor of one of the mesons, \PBtag, at the time of its decay determines the flavor of the other one, \PBsig, at the same instant~\cite{Bigi:1981qs, Oddone:1987up}.
The probability density for observing $\PBsig\to \Ppsi\PKzero$ at a time $\Delta t$ from when \PBtag decays with flavor \qtag ($1$ for \PBzero, $-1$ for \APBzero) is
\begin{align}
 P(\Delta t, \qtag) = {} &\frac{e^{-\abs*{\Delta t}/\tau}}{4\tau} \big\{1 + \qtag (1 - 2w)[\SCP \sine(\Delta m_{\Pdown} \Delta t) \nonumber\\
 &~ - \CCP \cosine(\Delta m_{\Pdown} \Delta t)]\big\},
    \label{eq:dt_cp_perf}
\end{align}
where 
\qtag is determined by a flavor tagging algorithm~\cite{Belle-II:2024lwr}, $w$ is the probability of an incorrect tag, $\tau$ is the \PBzero lifetime, 
and $\Delta m_{\Pdown}$ is the mass difference between the \PBzero mass eigenstates.\footnote{We use a system of units in which $\hbar=c=1$ and mass and frequency have the same dimension.}
Here $S$ and $C$, the parameters of interest, quantify mixing-induced and direct \CP violation, respectively. In the Standard Model, $\SCP = -\eta\sin2\phi_1$ and $\CCP = 0$ to good precision~\cite{DeBruyn:2014oga, Barel:2020jvf, Barel:2022wfr}, where $\eta$ is the \CP eigenvalue of the \PBsig decay products: $\eta=-1$ for $\PB\to \Ppsi \PKshortzero$ 
and $\eta=+1$ for $\PB\to \PJpsi \PKlongzero$. 
At \PB factories, the \PB mesons are boosted and have significant momentum in the laboratory frame, and $\Delta t$ is  determined from the relative displacement of their decay vertices.

To measure \CP parameters in flavor-tagged \PBzero decays, we must know $w$.
We determine it from events with the flavor-specific \PBsig decaying as $\PBzero\to\PDoptstarminus\Phad$, with $\Phad=\Ppiplus$ or $\PKplus$, for which
\begin{align}
    &P(\Delta t, \qsig, \qtag) = \nonumber\\
    &~ \frac{e^{-\abs*{\Delta t} / \tau}}{8\tau} \qty{1 - \qsig\qtag (1 - 2w) \cosine(\Delta m_{\Pdown} \Delta t)},
    \label{eq:dt_flav_perf}
\end{align}
where $\qsig=+1$ for $h^+$ and $\qsig=-1$ for $h^-$, neglecting the $\mathcal{O}(\num{e-4})$ wrong-sign 
contribution from $\PBzero\to\PDoptstarplus\Ppiminus$~\cite{Dunietz:1997in, Belle:2010igk, BaBar:2008xvo};
we implicitly include charge conjugated decays here and throughout.
Here we assume $w$ is independent of the \PBsig decay mode, as validated with simulation.

We reconstruct $\PBsig\to\PJpsi\PKshortzero$ candidates by combining
$\PJpsi\to\Pleptonplus\Pleptonminus$, where $\Plepton=e,\mu$,
with $\PKshortzero\to\Ppiplus\Ppiminus$ or
$\PKshortzero\to\Ppizero\Ppizero$.
For the $\PBsig\to\PpsiTwoS\PKshortzero$ decay,
we combine $\PpsiTwoS\to\Pleptonplus\Pleptonminus$ or
$\PpsiTwoS\to\PJpsi\Ppiplus\Ppiminus$ candidates with
$\PKshortzero\to\Ppiplus\Ppiminus$ candidates.
Finally, $\PBsig\to\PJpsi\PKlongzero$ candidates are reconstructed
by combining $\PJpsi\to\Pleptonplus\Pleptonminus$ candidates with
energy deposits in the detector compatible with a neutral kaon.
The values of \stwob and \CCP are extracted via a fit to the $\Delta t$ distributions using Eq.~(\ref{eq:dt_cp_perf}), modified to take into account
differences in the flavor tagger performance between 
$\PBzerotag$ and $\APBzerotag$, as well as the $\Delta t$ resolution and biases. 
We use the flavor tagger of Ref.~\cite{Belle-II:2024lwr}, which also 
determines the quality of its flavor assignments 
by the dilution factor, $r \in [0,1]$, which approximates $1 - 2w$.
To exploit the information on the flavor-tagging quality, the fit is performed simultaneously in seven disjoint intervals of $r$, or $r$ bins, defined by the edges $[0.0, 0.1, 0.25, 0.45, 0.6, 0.725, 0.875, 1.0]$, as in Ref.~\cite{Belle-II:2024lwr}.

We reconstruct the flavor-specific $\PBzero\to\PDoptstarminus\Phad$ decays from $\PDminus\to\PKplus\Ppiminus\Ppiminus$ and  $\PDstarminus\to\APDzero\Ppiminus$ with $\APDzero\to\PKplus\Ppiminus$, $\PKplus\Ppiminus\Ppizero$, or $\PKplus\Ppiminus\Ppiplus\Ppiminus$.
We fit the background-subtracted $\Delta t$ distributions~\prdcom{\cite{Pivk:2004ty}} to extract flavor tagger parameters, and determine the $\Delta t$ resolution model used for the modes with $\PKshortzero\to\Ppiplus\Ppiminus$. 
To account for the less precise $\PKzero$ momentum information in the modes with $\PKshortzero\to\Ppizero\Ppizero$ and $\PKlongzero$, we use a different resolution model. 
This model is determined from a 
 fit to the background-subtracted $\Delta t$ distribution of 
 $\PBzero\to \PJpsi\PKstarzero$ decays, with $\PKstarzero\to \PKplus\Ppiminus$, excluding the $\PKplus$ and $\Ppiminus$ tracks in the vertex fit.

 The selection and fit strategy are developed using simulated data and validated on collision data, and the systematic uncertainties are evaluated, while keeping the \CP-violation parameters hidden.


This paper is organized as follows. We first discuss the \belletwo detector and the simulation software used in the study in Sec.~\ref{sec:DetectorAndSimulation}.
Section~\ref{sec:recosec} describes the reconstruction and selection of the 
$\PBzero\to \Ppsi\PKzero$ modes. 
Sections~\ref{sec:jpsiKs_samplecomp} and~\ref{sec:jpsiKl_samplecomp} describe the signal and background contributions to the $\PBzero\to\Ppsi\PKshortzero$ and $\PBzero\to\PJpsi\PKlongzero$ samples.
Section~\ref{sec:tag_reso} presents the measurement of the flavor tagger and resolution parameters using flavor-specific decays.
We describe the decay-time fit of the  $\PBzero\to\Ppsi\PKzero$
modes  in Sec.~\ref{sec:dt_fit}. 
Systematic uncertainties are presented in Sec.~\ref{sec:systematics}
and conclusions in Sec.~\ref{sec:summary}.

\section{Detector and simulation}
\label{sec:DetectorAndSimulation}
We measure \stwob and \CCP  using a \SI{493 }{fb^{-1}} data sample collected with the \belletwo detector in 2020--2024.
The \belletwo detector~\cite{Belle-II:2010dht} is located
at the SuperKEKB accelerator~\cite{Akai:2018mbz},
which collides $7\,\si{GeV}$ electrons with $4\,\si{GeV}$ positrons
at and near the \FourS resonance.
The asymmetric beam energies result in a Lorentz boost
of $\beta\gamma \approx 0.28$ for the \FourS
in the laboratory frame.
The \belletwo detector is cylindrical and its symmetry axis, $z$, is nearly coincident with the direction of the electron beam. The detector includes a two-layer silicon-pixel detector~(PXD) surrounded by a four-layer double-sided silicon-strip detector (SVD)~\cite{Belle-IISVD:2022upf} and a 56-layer central drift chamber~(CDC).
These detectors reconstruct 
trajectories of charged particles (tracks).
Only one sixth of the second layer of the PXD was installed for 
the first \SI{362}{fb^{-1}} of data. A complete PXD was used for the next
\SI{36}{fb^{-1}} of data. Due to beam instabilities, the PXD was switched 
off for the last \SI{95}{fb^{-1}} of data. 
Beam backgrounds can degrade vertex reconstruction by increasing
the probability of incorrect PXD hit assignments.
Under the beam-background conditions encountered during data taking,
the incomplete second PXD layer has no significant impact
on the $\Delta t$ resolution.
However, operation without PXD degrades the $\Delta t$ resolution by approximately a factor of two. 
Hence, we use two sets of 
flavor tagging and resolution parameters: one for the \SI{398}{fb^{-1}} data with PXD on, and a second for the \SI{95}{fb^{-1}} of data with PXD off.

Surrounding the CDC, which also measures \dedx ionization energy-loss, is a time-of-propagation 
detector~\cite{BelleIITOP:2025} (TOP) in the barrel and an aerogel-based ring-imaging Cherenkov detector (ARICH)
in the forward ($+z$) endcap region.
These detectors provide information for charged-particle identification.
Surrounding them is an electromagnetic calorimeter (ECL) based on CsI(Tl) crystals that primarily measures the energies and arrival times of photons and electrons. It is surrounded by a superconducting solenoid magnet that provides a \SI{1.5}{T} field in the $z$ 
direction. The magnet's flux return is instrumented with a detector consisting of resistive-plate chambers and plastic scintillator modules (KLM) to detect muons, \PKlongzero, and neutrons.

Simulated data are used to estimate reconstruction efficiencies and background contributions, and to construct and validate fit models.
We generate $\APelectron\Pelectron\to\FourS\to\PB\APB$ using \EvtGen~\cite{Lange:2001uf} and
$\APelectron\Pelectron\to\Pquark\APquark$, where $\Pquark$ denotes a $u$, $d$, $s$, or $c$ quark, using \KKMC~\cite{Jadach:1999vf} and \Pythia~\cite{Sjostrand:2014zea}.
Particle decays are simulated using \EvtGen interfaced with \Pythia, and interactions with the detector using \Geant~\cite{Agostinelli:2002hh}.
The simulation includes effects of beam-induced backgrounds~\cite{Lewis:2018ayu}.
To study peaking backgrounds remaining after event selection in the $\PBzero\to\Ppsi\PKzero$ modes, we use a dedicated simulated sample of $\PBzero$ and $\PBplus$ decays to final
states containing a $\PJpsi$.
This sample is also used to construct histograms for the fit that determines the signal and background composition of the $\PBzero\to\PJpsi\PKlongzero$ sample.
In the following, we refer to these histograms as templates.
This $\PB\to\PJpsi X$ simulation sample corresponds to approximately $70$ times the luminosity of the data.
Events in both simulation and data are reconstructed using the \belletwo analysis software framework~\cite{Kuhr:2018lps,basf2-zenodo}.


\section{Reconstruction and selection}
\label{sec:recosec}

\subsection{Common reconstruction and selection}

Events are recorded using the Belle~II trigger system,
which rejects most $\APelectron\Pelectron \to \APtauon\Ptauon$ events using
 multiplicity requirements and $\APelectron\Pelectron \to\APelectron\Pelectron$ events using the total energy deposited in the ECL.
Except for pions from $\PKshortzero \to \pi^+\pi^-$ candidates, all charged tracks are required to be consistent with originating from the $\APelectron\Pelectron$ interaction point (IP) and lie within the CDC acceptance.
Electron and muon candidates are identified using particle-identification algorithms combining information from the CDC, TOP, ARICH, ECL, and KLM subdetectors. 
To account for bremsstrahlung photons, the electron momentum is corrected by adding the momenta of photons reconstructed within $50\,\si{mrad}$ of its initial direction.

Candidates for $\PJpsi\rightarrow\Pleptonplus\Pleptonminus$ are reconstructed from pairs of oppositely charged leptons satisfying 
$m(\APelectron\Pelectron) \in [2.90, 3.14]\,\si{GeV}$ and $m(\APmuon\Pmuon) \in [3.00, 3.14]\,\si{GeV}$ for the channels with $\PKshortzero \to \Ppiplus\Ppiminus$, and  $m(\APelectron\Pelectron) \in [3.02, 3.12]\,\si{GeV}$ and $m(\APmuon\Pmuon) \in [3.07, 3.12]\,\si{GeV}$ for the $\PBzero\to\PJpsi \PKshortzero(\Ppizero\Ppizero)$ and $\PBzero\to\PJpsi \PKlongzero$ channels.
The $e^+e^-$ mass window extends further below the nominal $\PJpsi$ mass to account for bremsstrahlung energy loss.
Wider mass windows are used for the low-background $\PKshortzero(\to\Ppiplus\Ppiminus)$ channels, while tighter requirements suppress fake-$\PJpsi$ backgrounds in the other modes.
Neutral pions are reconstructed from photon pairs requiring a mass in the interval $[0.12,0.15]\,\si{GeV}$ and subsequently constrained to the known $\Ppizero$ mass~\cite{PDG} using a kinematic fit. Candidates for $\PKshortzero\rightarrow\Ppiplus\Ppiminus$ are reconstructed from pairs of oppositely charged tracks requiring a mass in $[483,\,513]\,\si{MeV}$ and a flight distance,
computed using a kinematic fit, of at least $5$ times
its uncertainty. $\PKshortzero\rightarrow\Ppizero\Ppizero$ candidates are reconstructed from pairs of neutral pions with mass in the interval $[470,520]\,\si{MeV}$.

To suppress continuum $\Pe^+\Pe^-\rightarrow\Pq\Paq$ background, the ratio of the second to zeroth Fox-Wolfram moment~\cite{Fox:1978vu} is required to satisfy $R_2<0.4$. 

%
%

\subsection{$\PBzero\rightarrow\PJpsi\PKshortzero(\Ppiplus\Ppiminus)$}

Candidates for $\PBzero\rightarrow\PJpsi\PKshortzero$, with $\PKshortzero\rightarrow\Ppiplus\Ppiminus$, are reconstructed by combining a $\PJpsi$ candidate with a $\PKshortzero$ candidate. The $\PBzero$ candidate's beam-constrained mass,
\begin{equation}
M_{\mathrm{bc}}=\sqrt{{E_{\mathrm{beam}}^{*\,2}}-|\vec{p}_B^*|^2},
\end{equation}
where $E_{\mathrm{beam}}^*$ is the beam energy and  
$\vec{p}_B^*$ the $B$ momentum,
must satisfy $M_{\mathrm{bc}}>5.27\,\si{GeV}$.
Starred quantities are evaluated in the center-of-mass frame.
A loose requirement of $-0.1<\Delta E<0.2\,\si{GeV}$ is placed on the difference in energies
between the $B$ ($E_B$) and the beam, where
\begin{equation}
\Delta E = E_B^*-E^*_{\mathrm{beam}}. \label{eq:dE}
\end{equation}
 The tighter lower bound suppresses $\PB$ decays with higher multiplicity that are reconstructed with at least one missing $\Ppi$.

To improve the $\Delta E$ resolution, the $\PJpsi$ and $\PKshortzero$ candidates are constrained to their known masses~\cite{PDG}.

\subsection{\texorpdfstring{$\PBzero\rightarrow\PpsiTwoS\PKshortzero$}{B0->psi(2S) KS}}

Candidates for $\PBzero\rightarrow\PpsiTwoS(\Pleptonplus\Pleptonminus)\PKshortzero$ are reconstructed in the same manner as the $\PBzero\to\PJpsi\PKshortzero$ mode, requiring  $m(\APelectron \Pelectron) \in [3.49, 3.73]\,\si{GeV}$ and $m(\APmuon\Pmuon) \in [3.59, 3.73]\,\si{GeV}$.

Candidates for $\PpsiTwoS \to\PJpsi\Ppiplus\Ppiminus$ are reconstructed by combining a $\PJpsi$ candidate with two oppositely charged pions. 
Their mass is required to lie within $[3.676, 3.696]\,\si{GeV}$ after constraining the \PJpsi to its nominal mass.
A mass-constrained fit to the $\PJpsi$, $\PpsiTwoS$ and $\PKshortzero$ candidates is then performed before reconstructing the $\PBzero$ candidate. 
The requirements on $M_{\mathrm{bc}}$ and $\Delta E$ are the same as  those applied to the $\PBzero\to\PJpsi\PKshortzero(\Ppiplus\Ppiminus)$ channel.

\subsection{$\PBzero\rightarrow\PJpsi\PKshortzero(\Ppizero\Ppizero)$}

Candidates for $\PBzero\rightarrow\PJpsi\PKshortzero$, with
$\PKshortzero\rightarrow\Ppizero\Ppizero$, are reconstructed by combining a
$\PJpsi$ candidate with a $\PKshortzero$ candidate. 
To suppress misreconstructed $\PKshortzero$ candidates, a boosted decision tree (BDT) \cite{Chen:2016:XGBoost} is employed, using the energies and transverse momenta of the four photons, the reconstructed $\Ppizero$ and $\PKshortzero$ masses, and ECL cluster information such as photon-identification variables and distances to nearby tracks.
The requirement on the BDT output is chosen to reject approximately 95\% of misreconstructed \PKshortzero background, while retaining 85\% of the signal. 
The misreconstructed \PKshortzero  candidates  predominantly arise from beam-induced backgrounds and random combinations involving decay products from the \PBtag.

The $\PBzero$ candidate is reconstructed with a kinematic fit using mass-constrained
$\PJpsi$, $\Ppizero$ and $\PKshortzero$ candidates. 
We require $|\Delta E|<0.1\,\si{GeV}$ and $M_{\rm bc}>5.23\,\si{GeV}$. 

\subsection{$\PBzero\rightarrow\PJpsi\PKlongzero$}
\label{sec:reco_JPsiKL}

Candidates for $\PBzero\rightarrow\PJpsi\PKlongzero$ are reconstructed by
combining a $\PJpsi$ candidate  with a $\PKlongzero$ candidate identified from
clusters reconstructed in the KLM and ECL detectors. Since the
$\PKlongzero$ energy is not measured, the $\PBzero$ four-momentum is determined
from the measured $\PJpsi$ four-momentum, the reconstructed
$\PKlongzero$ flight direction and the nominal $\PBzero$ mass constraint. The corresponding energy difference is denoted 
\DeltaEKL in this case.
We further require $E_{\PJpsi}^{*}>3.4\,{\rm GeV}$
and $\DeltaEKL<0.08\,\si{GeV}$ to suppress backgrounds containing additional unreconstructed pions.

A  BDT combining cluster and event-level information is used to
suppress fake $\PKlongzero$ candidates. 
The BDT is trained on 24 inputs using the simulated $\PB\to \PJpsi X$ sample. For ECL clusters, the inputs include the cluster energy, its position, and its distance to the nearest track, together with shower-shape
observables characterizing the compactness and symmetry of the energy deposit, and the output of a dedicated classifier based on the crystal pulse shapes. 
For KLM clusters, the inputs include the cluster position, the number of layers spanned, the largest opening angle with any other KLM cluster in the event, the distance of the nearest track to a cluster, and the output of a dedicated classifier using additional low-level track-matching information and KLM cluster properties.
To accommodate combined ECL and KLM clusters, the opening angle between the two clusters is also included.
The requirement on the BDT output is chosen to maximize signal significance. For events with multiple $\PBzero\to\PJpsi\PKlongzero$ candidates, only the candidate with the highest $\PKlongzero$ BDT output is retained.
Together, the BDT requirement and best-candidate selection reject more than 90\% of fake $\PKlongzero$ candidates.
The corresponding signal-event efficiency is 74\%.

\subsection{Control samples for the $\PBzero\rightarrow\PJpsi\PKlongzero$ analysis}

Two dedicated control samples are reconstructed to validate the background
model and fit procedure for the
$\PBzero\rightarrow\PJpsi\PKlongzero$ analysis.


The first is a $\PBzero\to\PJpsi\PKshortzero(\Ppiplus\Ppiminus)$ control sample, selected using the same procedure as the $\PBzero\to\PJpsi\PKlongzero$ signal channel, except that the $\PKlongzero$ cluster requirements are
replaced by the $\PKshortzero$ mass and flight-distance requirements.
Since the $\PKshortzero$ four-momentum is measured, the standard $\Delta E$ of Eq.~(\ref{eq:dE}) is computed and its distribution is used to constrain the simulated background composition.
To emulate the $\PKlongzero$ reconstruction, we additionally ignore the measured $\PKshortzero$ energy and compute $\Delta E_B$ using the nominal $\PBzero$ mass constraint.
The resulting $\Delta E_B$ distribution is used to validate the background model  under the same kinematic reconstruction as the signal channel.


A second, background-dominated control sample is constructed by rotating the reconstructed $\PJpsi$ momentum azimuthal angle by $180^\circ$ around the beam axis in the center-of-mass frame before reconstructing the $\PBzero$ candidate.
The remainder of the reconstruction is identical to that of the signal channel.
This procedure almost entirely removes signal events (the remaining signal fraction is approximately $5\%$).
The $\PJpsi$-rotated control sample is enriched in true $\PJpsi$ candidates
combined with a fake $\PKlongzero$ cluster or a true $\PKlongzero$ originating from a different \PB meson than the $\PJpsi$ candidate. 
True $\PKlongzero$ candidates are classified as correlated or uncorrelated depending on whether they originate from the same \PB meson as the $\PJpsi$ candidate or from the other \PB meson.

The yields observed in the rotated sample therefore provide a
data-driven constraint on the fake $\PKlongzero$ and uncorrelated true $\PKlongzero$ rates.
The same rotation procedure is applied to the
 $\PBzero\to\PJpsi\PKshortzero$ control sample and is used to constrain
its background composition.

\subsection{Vertex fit}

The decay-time difference between the signal-side and tag-side $\PBzero$ mesons is obtained from the separation of their reconstructed decay vertices along the boost direction of the \PUpsilonFourS. The signal-side vertex is reconstructed from the charged decay products of the  $\PBzero$ candidate, while the tag-side vertex is reconstructed using tracks remaining in the rest of the event. Only tracks consistent with originating from the IP and with hits in the PXD (for data with PXD), SVD and CDC are considered in the tag-side vertex fit. 

For all decay channels with $\PKshortzero\to\Ppiplus\Ppiminus$, 
the \PBsig momentum is well measured, and the \PBtag momentum is taken to be opposite that of the \PBsig candidate in
the $e^+ e^-$ center-of-mass frame.
The \PBsig decay vertex is determined by fitting its decay chain with the TreeFit algorithm~\cite{Hulsbergen:2008yv,Belle-IIanalysissoftwareGroup:2019dlq}, while the \PBtag vertex is reconstructed by fitting   its decay products with the Rave adaptive algorithm~\cite{Waltenberger:2008zza},
which reduces the impact of tracks displaced by potential intermediate $\PD$ decays without requiring knowledge of the \PBtag decay chain.
The decay vertex position is constrained such that the direction of each  $\PB$, as determined from its decay vertex and the IP, is parallel to its momentum vector. The mean IP position is measured from $\APelectron\Pelectron\to\APmuon\Pmuon$ events. This IP constraint enhances the selection efficiency by allowing us to determine the vertex of a \PBtag with only one track in the rest of the event.

For the $\PBzero\to \PJpsi \PKlongzero$ and $\PBzero\to\PJpsi\PKshortzero(\Ppizero\Ppizero)$ channels,
we fit the \PBsig vertex with the \texttt{kFit} algorithm~\cite{Belle-IIanalysissoftwareGroup:2019dlq} using only the two lepton tracks. Because the \PBsig momentum
direction is less precisely known in this case, we adjust the 
\PBsig and \PBtag decay vertex positions constraining each $\PB$ 
flight direction to be along the $\PUpsilonFourS$ boost direction.

Vertex fits are required to converge, and the estimated uncertainty on $\Delta t$, $\sigma_{\Delta t}$, must satisfy $\sigma_{\Delta t}<2.0\,\si{ps}$.

Following the event selection, but before best-candidate selection, the average numbers of reconstructed candidates per event in data  are $1.01$, $1.01$, $1.06$, $1.07$, and $1.64$ for the $\PJpsi\PKshortzero(\pi^+\pi^-)$, $\PpsiTwoS(\Pleptonplus\Pleptonminus)\PKshortzero$, $\PpsiTwoS(\PJpsi\Ppiplus\Ppiminus)\PKshortzero$, $\PJpsi\PKshortzero(\Ppizero\Ppizero)$, and $\PJpsi\PKlongzero$ channels.
For events with multiple candidates in a given channel, only the candidate with the highest signal-side vertex-fit $\chi^2$ probability is retained, except for the $\PBzero\to\PJpsi\PKlongzero$ channel, where the candidate with the highest BDT output is selected.
After combining the channels, the average number of candidates per event is $1.001$.
Candidates from different channels in the same event are retained.


\section{$\PBzero\to \Ppsi \PKshortzero$ signal extraction}
\label{sec:jpsiKs_samplecomp}

To account for differences
in signal and background distributions, 
the four reconstructed $\PBzero \to \Ppsi \PKshortzero$ final states are treated
as distinct samples in the signal extraction.

\subsection{$\PBzero\to\PJpsi(\Pleptonplus\Pleptonminus)\PKshortzero(\Ppiplus\Ppiminus)$ and $\PBzero\to\PpsiTwoS(\Pleptonplus\Pleptonminus)\PKshortzero(\Ppiplus\Ppiminus)$ }

The signal and background contributions to the $\PBzero\to\PJpsi(\Pleptonplus\Pleptonminus)\PKshortzero(\Ppiplus\Ppiminus)$ and $\PBzero\to\PpsiTwoS(\Pleptonplus\Pleptonminus)\PKshortzero(\Ppiplus\Ppiminus)$ samples are determined using an unbinned maximum-likelihood fit to the $\Delta E$ distribution.
The fit is performed simultaneously for both channels and separately for data with or without PXD. 
For both channels, the signal is modeled by the sum of two Crystal Ball functions~\cite{Skwarnicki:1986xj} sharing a common mean, one with a tail toward lower $\Delta E$ values and the other with a tail toward higher $\Delta E$ values.
The tail parameters are fixed from simulation, while a common mean shift and width scale factor, shared between the $\PJpsi$ and $\PpsiTwoS$ modes, are left free in the fit. The backgrounds contain no peaking structure, and their $\Delta E$ distributions are parameterized by an exponential function with 
free slope parameters taking different values for the $\PJpsi$ and 
$\PpsiTwoS$ channels. 

The signal yields are parameterized in terms of the total signal yields in each decay mode and the fractions of events in the seven $r$ bins. The total signal yields and six independent $r$-bin fractions, common to the $\PJpsi$ and $\PpsiTwoS$ modes, are free parameters of the fit. The background $r$-bin fractions are fixed from simulation.

\begin{figure*}[htbp]
    \centering
    \begin{overpic}[width=0.38\textwidth]
    {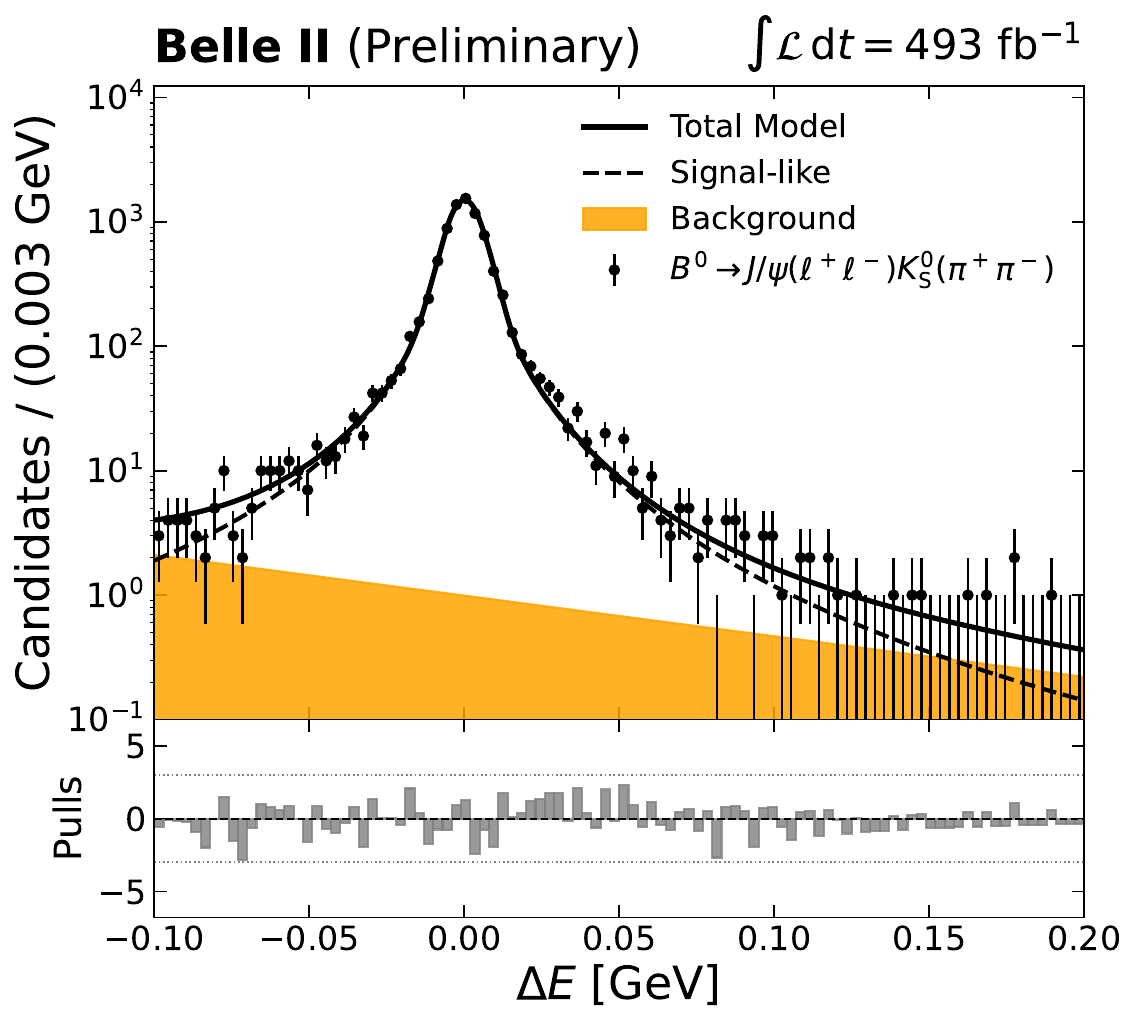}
        \put(15,70){ \color{black}{\bf \footnotesize (a) }}
    \end{overpic}
    \begin{overpic}[width=0.38\textwidth]
    {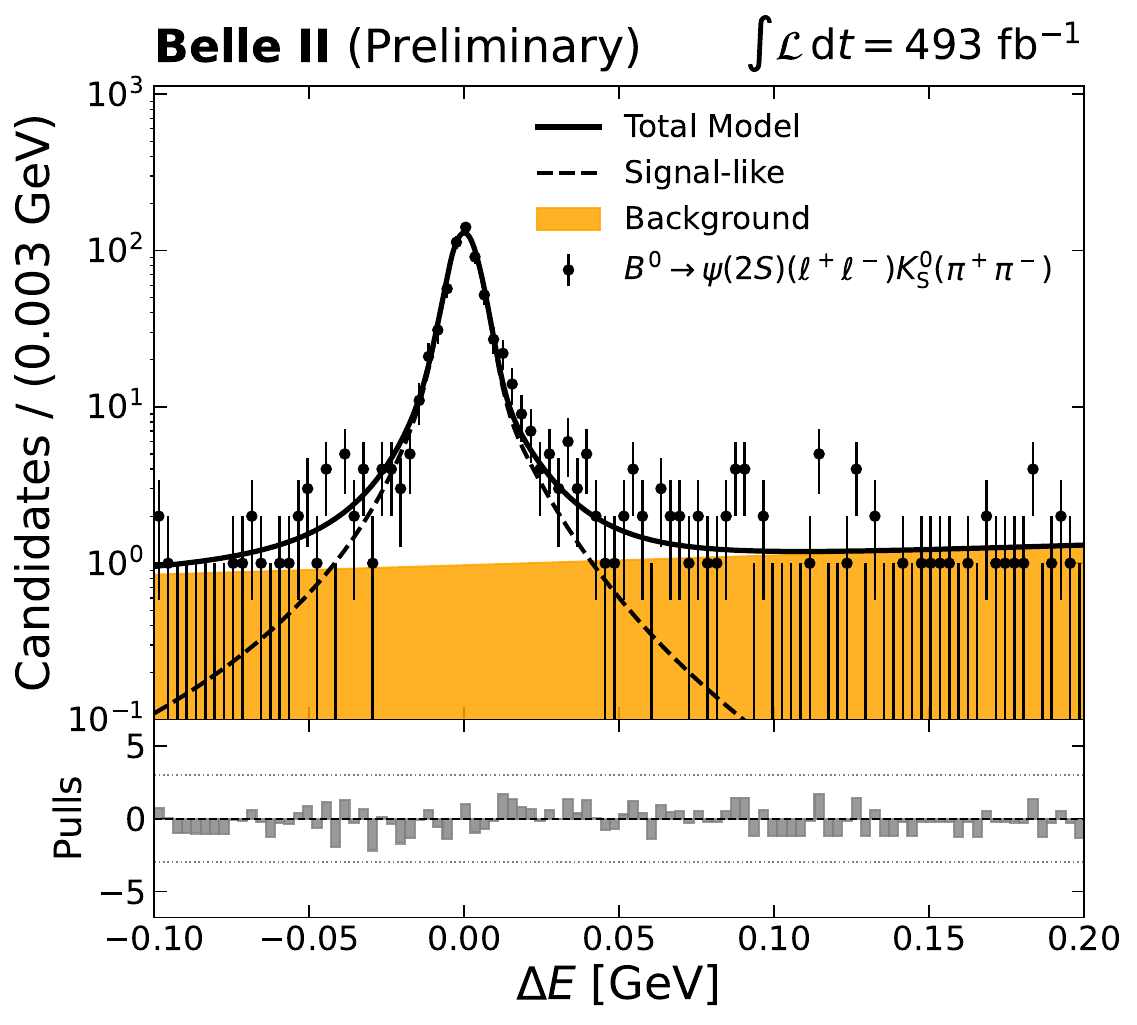}
        \put(15,70){ \color{black}{\bf \footnotesize (b) }}
    \end{overpic}
    
    \begin{overpic}[width=0.38\textwidth]
    {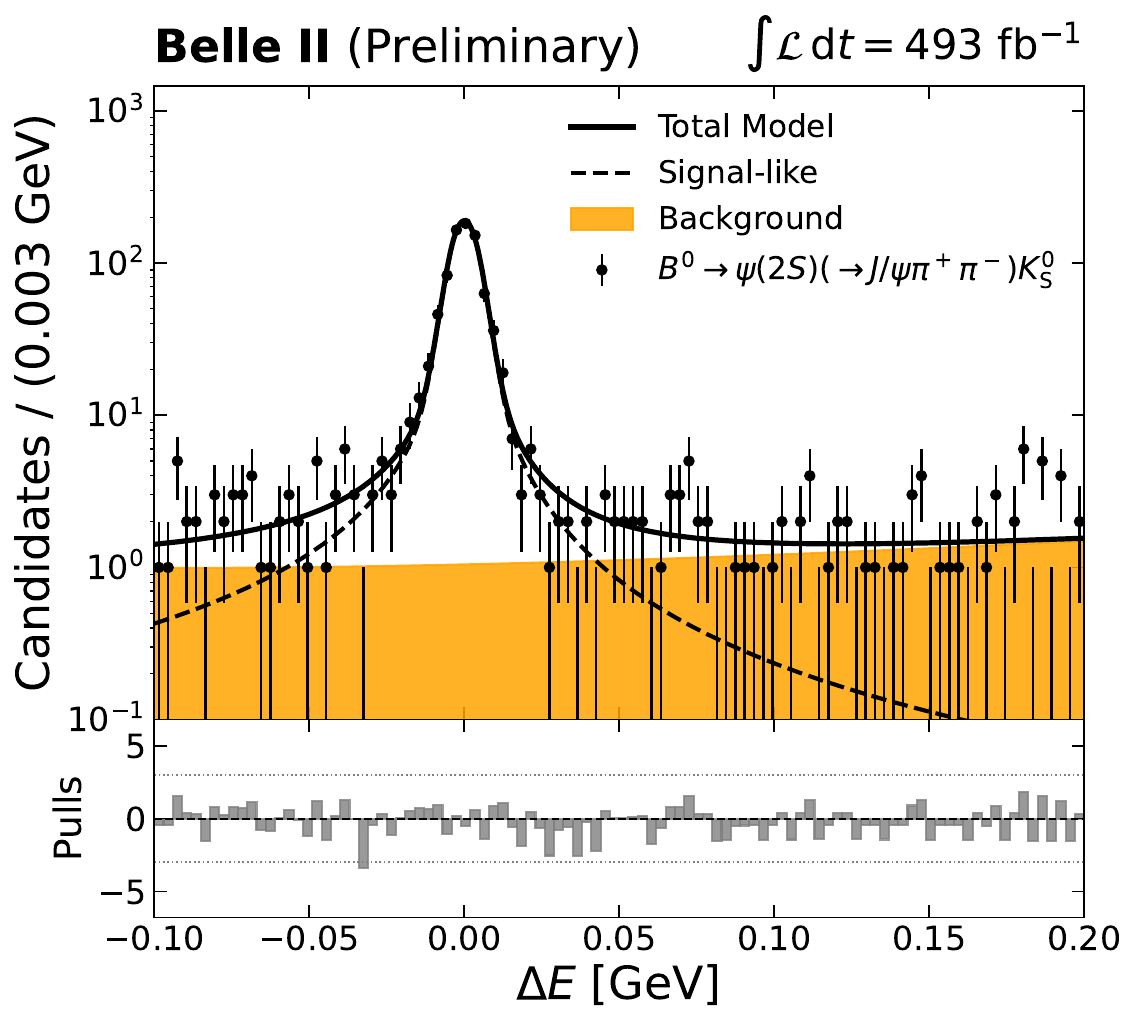}
        \put(15,70){ \color{black}{\bf \footnotesize (c) }}
    \end{overpic}
    \begin{overpic}[width=0.38\textwidth]
    {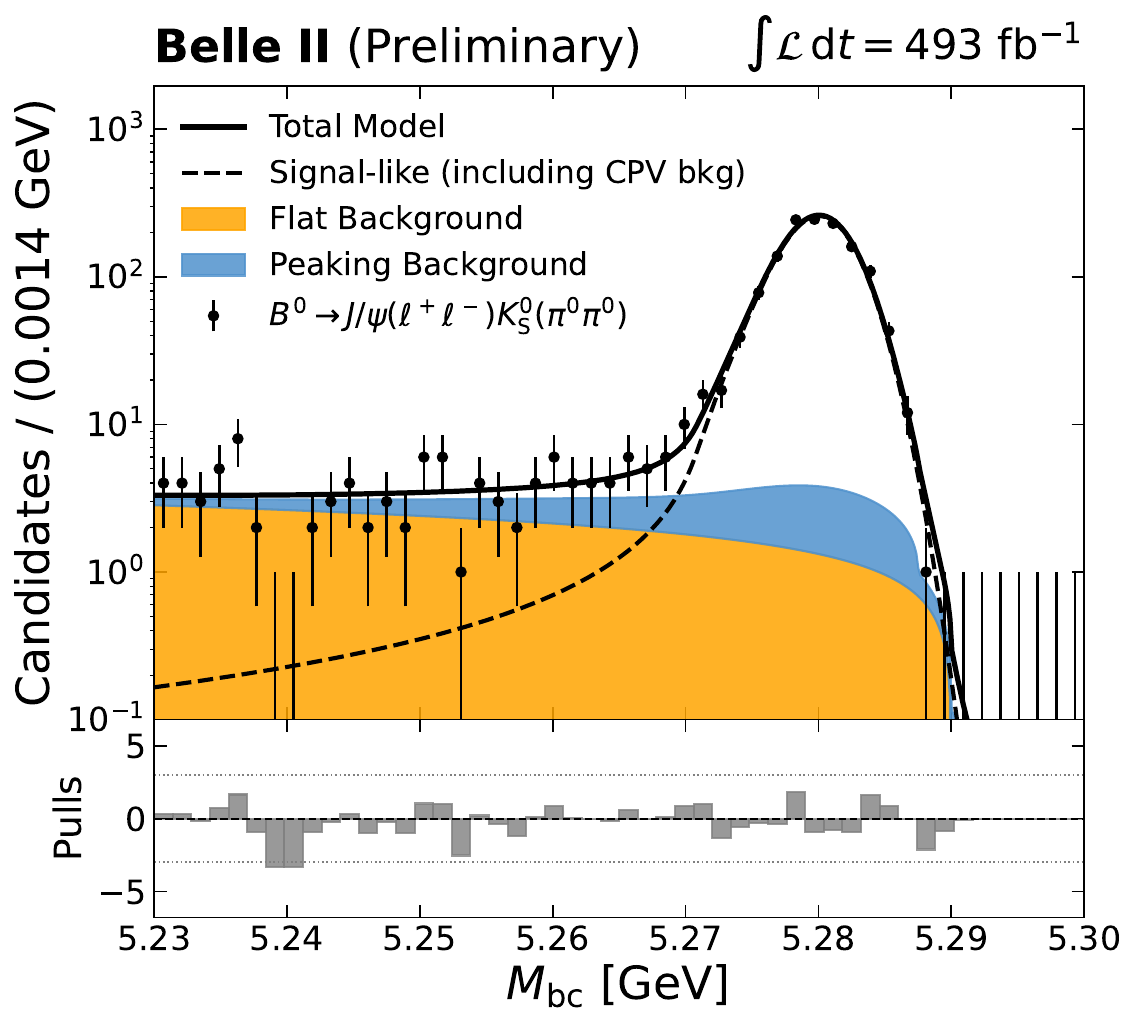}
        \put(75,70){ \color{black}{\bf \footnotesize (d) }}
    \end{overpic}

    \caption{ Fit projections for the $\PBzero\to\Ppsi \PKshortzero$ channels: $\Delta E$ for (a) $\PBzero\to\PJpsi(\Pleptonplus\Pleptonminus)\PKshortzero(\Ppiplus\Ppiminus)$, (b) $\PBzero\to\PpsiTwoS(\Pleptonplus\Pleptonminus)\PKshortzero(\Ppiplus\Ppiminus)$, and (c) $\PBzero\to\PpsiTwoS(\PJpsi\Ppiplus\Ppiminus)\PKshortzero(\Ppiplus\Ppiminus)$; and $M_{\rm bc}$ for (d) $\PBzero\to\PJpsi(\Pleptonplus\Pleptonminus)\PKshortzero(\Ppizero\Ppizero)$. 
    } 
    \label{fig:psiKS_deltaEMbc_fit} 
\end{figure*}

The fitted $\Delta E$ distribution is shown in Fig.~\ref{fig:psiKS_deltaEMbc_fit}(a) and (b), and the signal yields are 
reported in Table~\ref{tab:signal_yields}.

\begin{table}[tb]
    \centering
    \caption{Signal yields extracted from the fits to the five $\PBzero \to \psi \PKzero$ signal samples and the  $\PBzero \to \PDoptstarminus\Ppiplus$ and  $\PBzero \to \PJpsi\PKstarzero$ control samples.}
    \label{tab:signal_yields}
    \begin{tabular}{l r}
        \hline\hline
        Channel & Yield \\
        \hline
        $\PBzero \to \PJpsi\PKshortzero(\Ppiplus\Ppiminus)$
            & $8410 \pm 94$ \\
        $\PBzero \to \PJpsi\PKshortzero(\Ppizero\Ppizero)$
            & $1299 \pm 54$ \\
        $\PBzero \to \PpsiTwoS\PKshortzero(\Ppiplus\Ppiminus)$
            & $635 \pm 27$ \\
        $\PBzero \to \PpsiTwoS(\PJpsi\Ppiplus\Ppiminus)\PKshortzero(\Ppiplus\Ppiminus)$
            & $853 \pm 32$ \\
        $\PBzero \to \PJpsi\PKlongzero$
            & $8034 \pm 120$ \\
        \noalign{\vskip 0.4em}
        $\PBzero \to \PDoptstarminus\Ppiplus$
            & $99027 \pm 354$ \\
        $\PBzero \to \PJpsi\PKstarzero$
            & $18736 \pm 151$ \\
        \hline\hline
    \end{tabular}
\end{table}

\subsection{$\PBzero\to\PpsiTwoS(\PJpsi\Ppiplus\Ppiminus)\PKshortzero(\Ppiplus\Ppiminus)$}

The signal and background composition of the $\PBzero\to\PpsiTwoS(\PJpsi\Ppiplus\Ppiminus)\PKshortzero(\Ppiplus\Ppiminus)$ candidates is determined from an unbinned maximum-likelihood fit to the $\Delta E$ distribution. Simulation studies indicate that $\PBzero\to\PJpsi\PKshortzero\Ppiplus\Ppiminus$ decays, with resonant or non-resonant $\PKshortzero\Ppiplus\Ppiminus$ systems, contribute a peaking background corresponding to approximately $1.6\%$ of the signal yield. Since this background has a $\Delta E$ distribution that is indistinguishable from that of the signal, the fitted signal-like component comprises both the true $\PBzero\to\PpsiTwoS(\PJpsi\Ppiplus\Ppiminus)\PKshortzero$ signal and this peaking background contribution.

The signal-like component is modeled by the sum of two Crystal Ball functions, using the same parameterization as described for the $\PBzero\to\PJpsi(\Pleptonplus\Pleptonminus)\PKshortzero(\Ppiplus\Ppiminus)$ mode, while the combinatorial background is described by an exponential function. The fitted $\Delta E$ distribution is shown in Fig.~\ref{fig:psiKS_deltaEMbc_fit}(c), and the fitted yield of the signal-like component is reported in Table~\ref{tab:signal_yields}.

\subsection{$\PBzero\to\PJpsi(\Pleptonplus\Pleptonminus)\PKshortzero(\Ppizero\Ppizero)$}

The signal and background contributions to the $\PBzero\to\PJpsi(\Pleptonplus\Pleptonminus)\PKshortzero(\Ppizero\Ppizero)$ candidates are determined from an unbinned maximum-likelihood fit to the $M_{\rm bc}$ distribution. Due to the high photon multiplicity in the final state, the $\Delta E$ distribution exhibits a sizable, irregular peaking background.

Simulation studies indicate that peaking backgrounds remaining after the selection amount to approximately $4\%$ of the selected signal in the region $M_{\rm bc}>5.27\,\si{GeV}$. About three quarters of this contribution originates from \CP eigenstates, while the remainder comes from flavor-specific decays. 
The effective \CP eigenvalue is defined as
\begin{equation}
    \eta_{\rm eff} = \sum_i f_i \cdot \eta_i,
    \label{eqn:effective_etaCP}
\end{equation}

\noindent where $f_i$ is the fraction of the $i$-th component (including signal and peaking backgrounds) in this region and $\eta_i$ is its corresponding \CP eigenvalue. From simulation, we determine $\etaeff = -0.99$. The remaining peaking background from flavor-specific decays is modeled separately.

The signal-like component is described by the sum of a Gaussian and a Crystal Ball function with a tail towards lower $M_{\rm bc}$ values. The flavor-specific peaking background is modeled by the sum of an Argus function and a Gaussian, while the combinatorial background is described by an Argus function. 
The free parameters of the fit are the signal-like yield, the six independent signal $r$-bin fractions, the mean shift and width scale factor of the signal-like component, and the Argus shape parameter describing the combinatorial background. 
The ratio of the flavor-specific peaking-background
yield to the signal yield is fixed from simulation.
 The fitted $M_{\rm bc}$ distribution is shown in Fig.~\ref{fig:psiKS_deltaEMbc_fit}(d), and the fitted signal-like yield is reported in Table~\ref{tab:signal_yields}.


\section{$\PBzero\to \PJpsi \PKlongzero$ signal extraction}
\label{sec:jpsiKl_samplecomp}

\subsection{$\PBzero\to\PJpsi\PKlongzero$ \DeltaEKL fit}

The \DeltaEKL distribution of the $\PBzero\to\PJpsi\PKlongzero$ sample is fitted
to determine the yields of signal and background components entering the time-dependent fit.
The dominant backgrounds are partially reconstructed
$\PB\to\PJpsi\PKlongzero X$ decays with additional unreconstructed particles and are
modeled using simulated $\PB\to\PJpsi X$ events.

The relative normalizations of the simulated background components are
calibrated using a simultaneous fit to the standard $\Delta E$
distributions of the unrotated and rotated-$\PJpsi$
$\PBzero\to\PJpsi\PKshortzero$ control samples, computed using the
measured $\PKshortzero$ four-momentum.
To constrain the partially reconstructed backgrounds, the fit is performed over an extended $\Delta E$ range that includes the signal region and the low-$\Delta E$ sideband.
The contribution from $\PB\to\PJpsi\PKstar$ decays relative to
$\PBzero\to\PJpsi\PKshortzero$ is fixed to the expectation from simulation, accounting for the measured branching fractions.
The relative contribution from
$\PB\to\PJpsi K^{**}(\PKzero X)$ decays, where $K^{**}$ denotes a kaon resonance heavier than the $\PKstar(892)$, is not constrained by existing measurements and is therefore left free in the fit.
The smaller contributions from $\PB\to\PpsiTwoS(\PJpsi\Ppiplus\Ppiminus)X$ and $\PB\to\chi_c(\PJpsi\gamma)X$ decays are Gaussian constrained according to their measured branching fractions.
A further free parameter accounts for uncorrelated background, in which the $\PJpsi$ and $\PKzero$ originate from different \PB mesons; this component is constrained primarily by the rotated sample.

\begin{figure}
    \centering
    \includegraphics[width=0.50\textwidth]{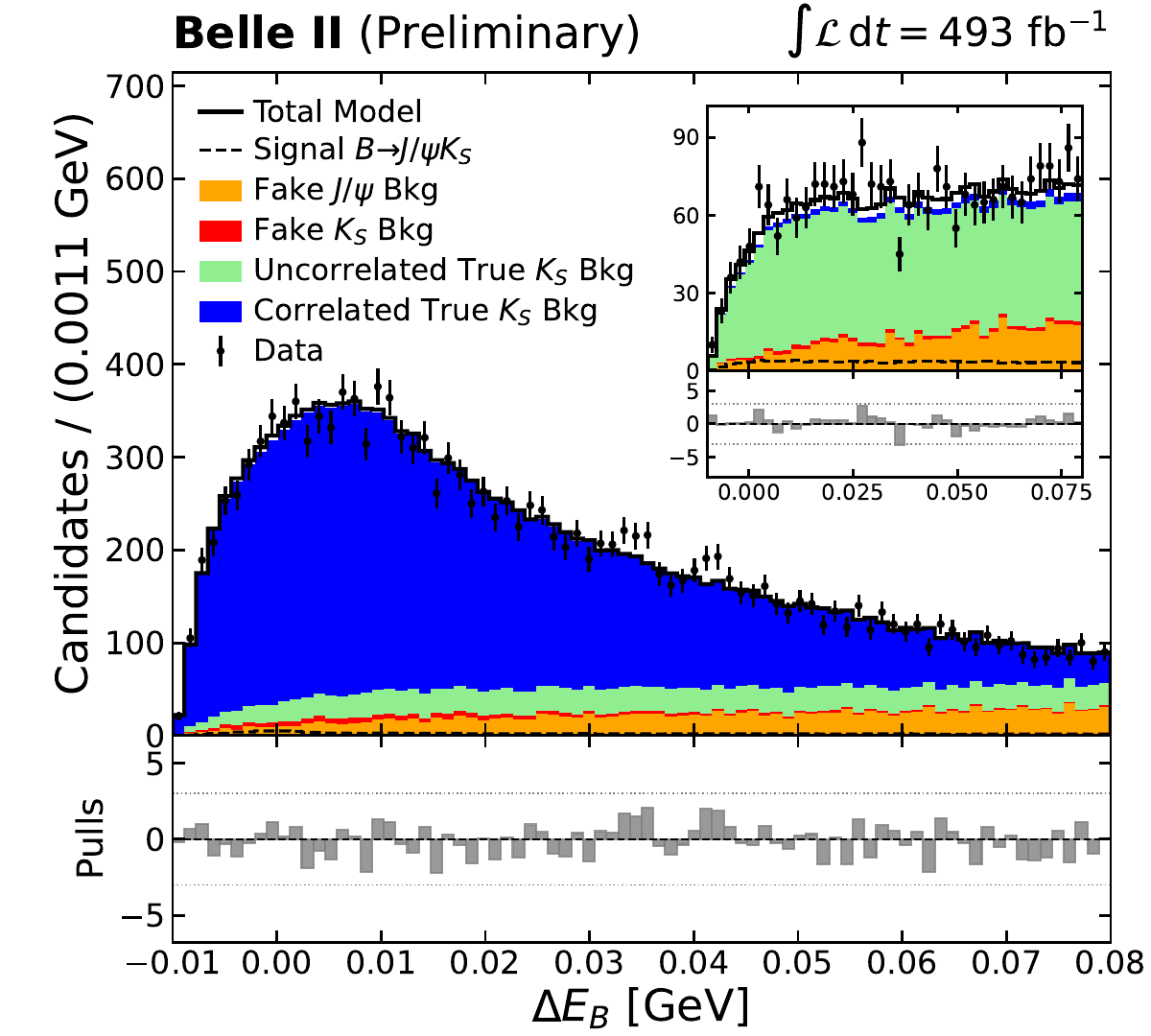}
        \includegraphics[width=0.50\textwidth]{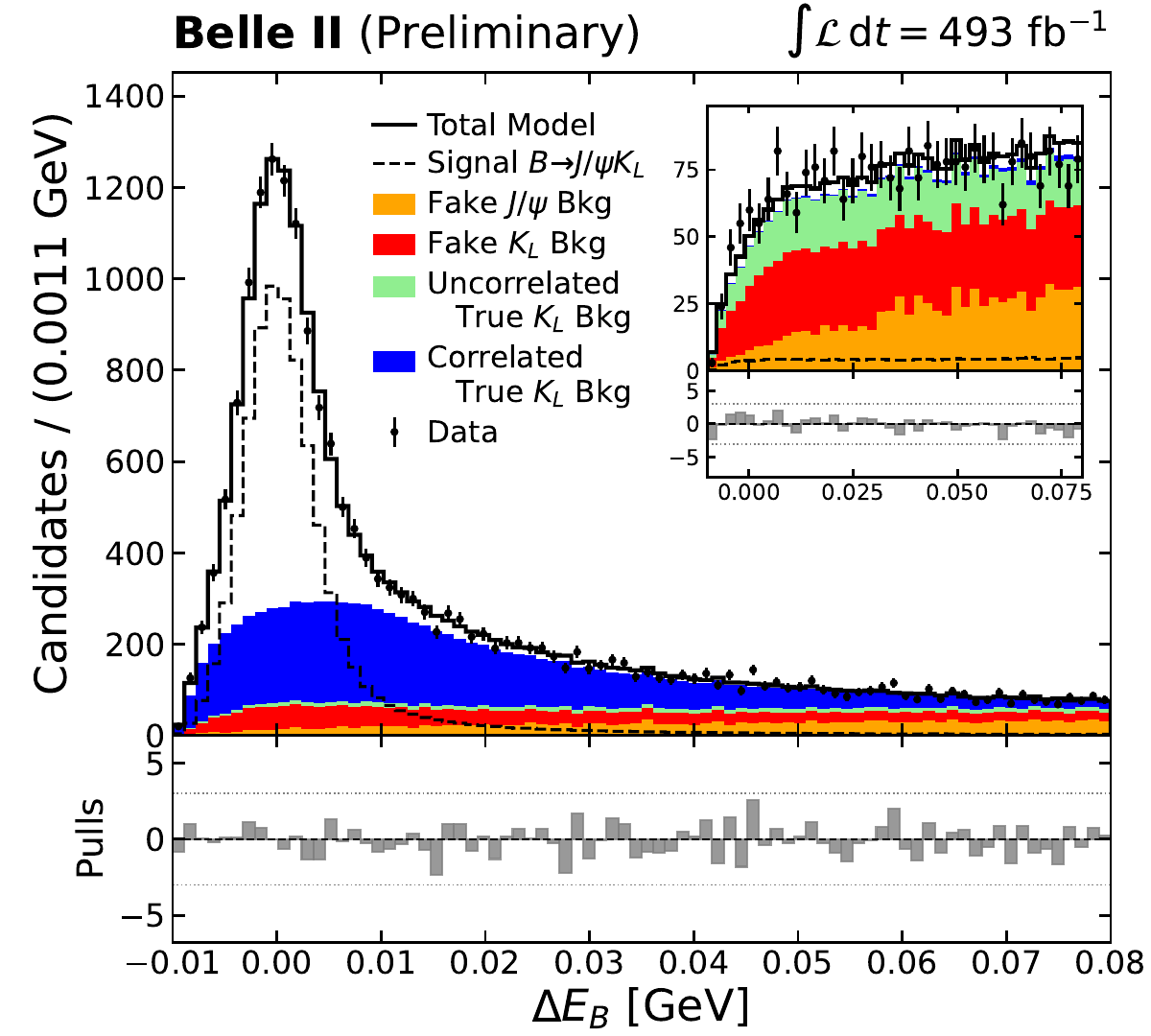}
    \caption{Fits of the \DeltaEKL distribution for the $\PKlongzero$-emulated $\PBzero\to\PJpsi\PKshortzero$ control sample, with the $\PBzero\to\PJpsi\PKshortzero$ component vetoed, (top) and the $\PBzero\to\PJpsi\PKlongzero$ signal sample (bottom). The insets show the corresponding distribution of the respective rotated control samples of each mode. }
    \label{fig:KL_KSX}
\end{figure}

The resulting corrections to the simulated background composition are validated using the same $\PBzero\to\PJpsi\PKshortzero$ control sample with the $\PKlongzero$-emulated reconstruction, after vetoing the $\PBzero\to\PJpsi\PKshortzero$ contribution.
The corrected simulation provides a good description of the \DeltaEKL distribution, as shown in Fig.~\ref{fig:KL_KSX}, and the same corrections are applied to the simulated templates used in the $\PBzero\to\PJpsi\PKlongzero$ fit.


We perform an unbinned maximum-likelihood template fit to the
$\DeltaEKL$ distributions of selected
$\PBzero\to\PJpsi\PKlongzero$ candidates,
simultaneously across the seven $r$ bins and the
nominal and rotated samples, separately for data
with and without PXD.
The signal and backgrounds containing true $\PJpsi$ candidates are
described by templates obtained from the
$\PB\to\PJpsi X$ simulation after applying the corrections determined
from the 
$\PBzero\to\PJpsi\PKshortzero$ control sample.
The contribution from fake
$\PJpsi$ candidates is determined from the $\PJpsi$ mass
sidebands in data.

The fit is parameterized in terms of data-to-simulation scale factors,
\begin{equation}
\begin{aligned}
n_i^{\rm sig}      &= s_i^{\rm sig}\,n_{0,i}^{\rm sig},\\
n_i^{\rm fake} &= s_i^{\rm fake}\,n_{0,i}^{\rm fake},\\
n_i^{\rm true}   &= s^{\rm true}\,n_{0,i}^{\rm true},
\end{aligned}
\end{equation}
where $n_{0}$ denotes the expectation from simulation and the index $i$ denotes the $r$ bin.
The signal and fake-$\PKlongzero$ scale factors, 
$s_i^{\rm sig}$ and $s_i^{\rm fake}$, are allowed to vary
independently in each $r$ bin, while a single scale factor,
$s^{\rm true}$, is used for
the true-$\PKlongzero$ background to stabilize the fit.
All scale factors are shared between the nominal and rotated-$\PJpsi$ 
control sample.
The \DeltaEKL fit projection is shown in Fig.~\ref{fig:KL_KSX}, and the corresponding signal yield is reported in Table~\ref{tab:signal_yields}. Candidates in the signal region, $\DeltaEKL<0.01\,\si{GeV}$, are retained for the \CP asymmetry measurement. In this region, the dominant background arises from candidates containing a genuine $\PJpsi$. 
The composition of this background is determined from simulation, 
after applying the corrections from the $\PBzero\to\PJpsi\PKshortzero$ control sample, and is dominated by $\PBplus\to\PJpsi\PKstarplus(\PKlongzero\Ppiplus)$ (45\%) and $\PBzero\to\PJpsi\PKstarzero(\PKlongzero\Ppizero)$ (19\%) decays. The contributions from $\PBzero\to\PJpsi\PKshortzero$, $\PB\to\chi_{c}(\PJpsi\gamma)X$, and $\PB\to\PpsiTwoS(\PJpsi\Ppi\Ppi)X$ decays amount to 4\%, 8\%, and 3\%, respectively. The remaining 21\% arises predominantly from $\PB\to\PJpsi K^{**}$ decays.
The effective \CP eigenvalue of the signal and \CP-violating backgrounds, defined in Eq.~(\ref{eqn:effective_etaCP}), is $r$-dependent and has an average value of $\eta_{\rm eff}\approx 0.8$.
This assumes the \CP content of the $\PB\to\PJpsi K^{**}$ backgrounds to be zero, with a small systematic uncertainty assigned to account for possible deviations from this assumption.
For $\PBzero\to\PJpsi\PK^{*0}(\PKzero\Ppizero)$, $\eta_{\rm eff}$ is computed from the measured \CP-odd polarization fraction~\cite{PDG},
 taking into account acceptance effects.

\section{Flavor tagging and resolution}
\label{sec:tag_reso}

\subsection{$\PB\to \PDoptstarminus\Phad$ decay-time fit}

The calibration of the flavor-tagging and decay-time resolution parameters using $\PBzero\to\PDoptstarminus\Phad$ decays closely follows the procedure of Ref.~\cite{Belle-II:2024lwr},
using the same reconstruction and selection criteria.
The \PBsig and \PBtag decay vertices are determined using the \PBsig flight direction, as for the $\PBzero\to\Ppsi\PKzero$ modes with $\PKshortzero\to\Ppiplus\Ppiminus$.

\begin{figure*}
    \centering
    \begin{minipage}{0.44\linewidth}
        \raggedleft
        \begin{overpic}[width=0.88\textwidth]{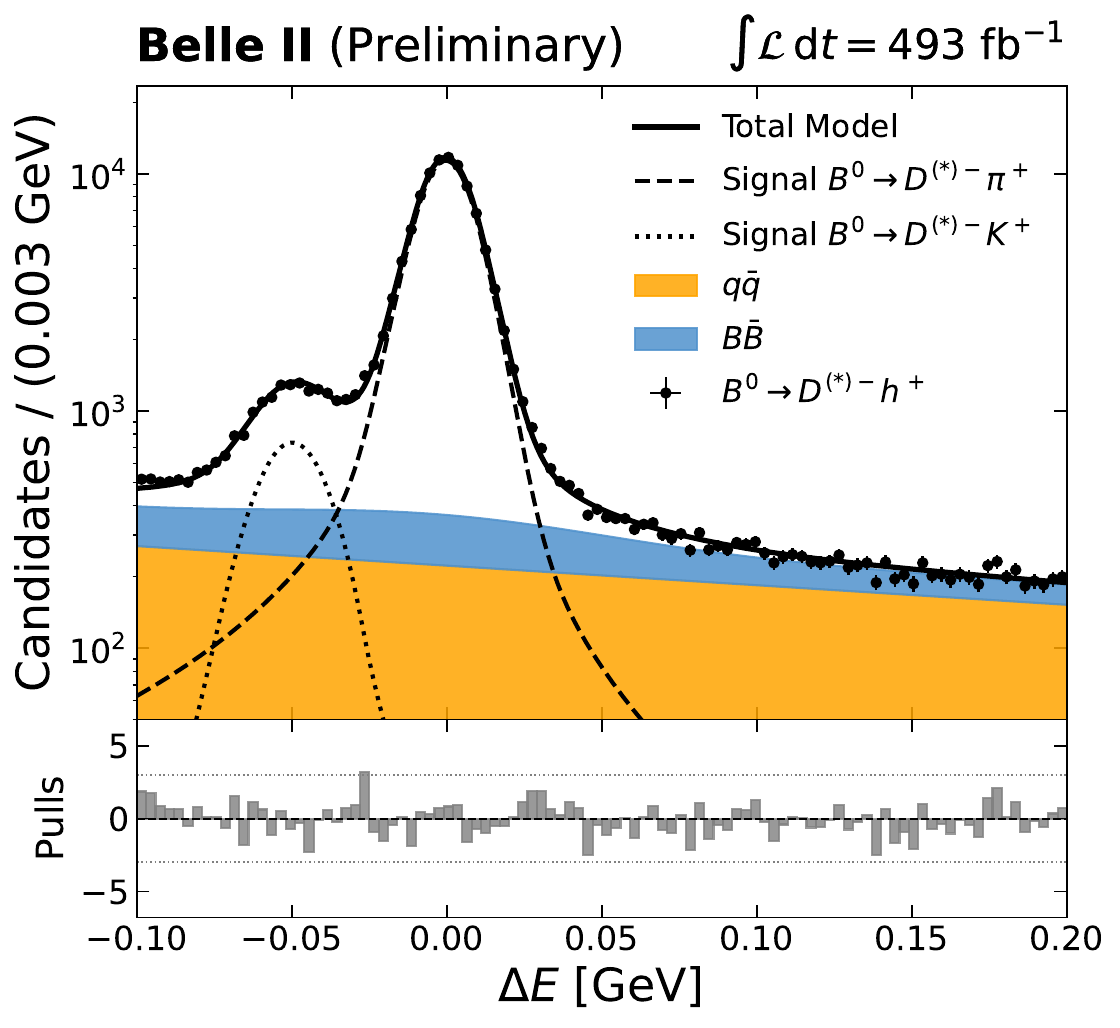}
            \put(15,70){ \color{black}{\bf \footnotesize (a) }}
        \end{overpic}  

        \begin{overpic}[width=1.0\linewidth]{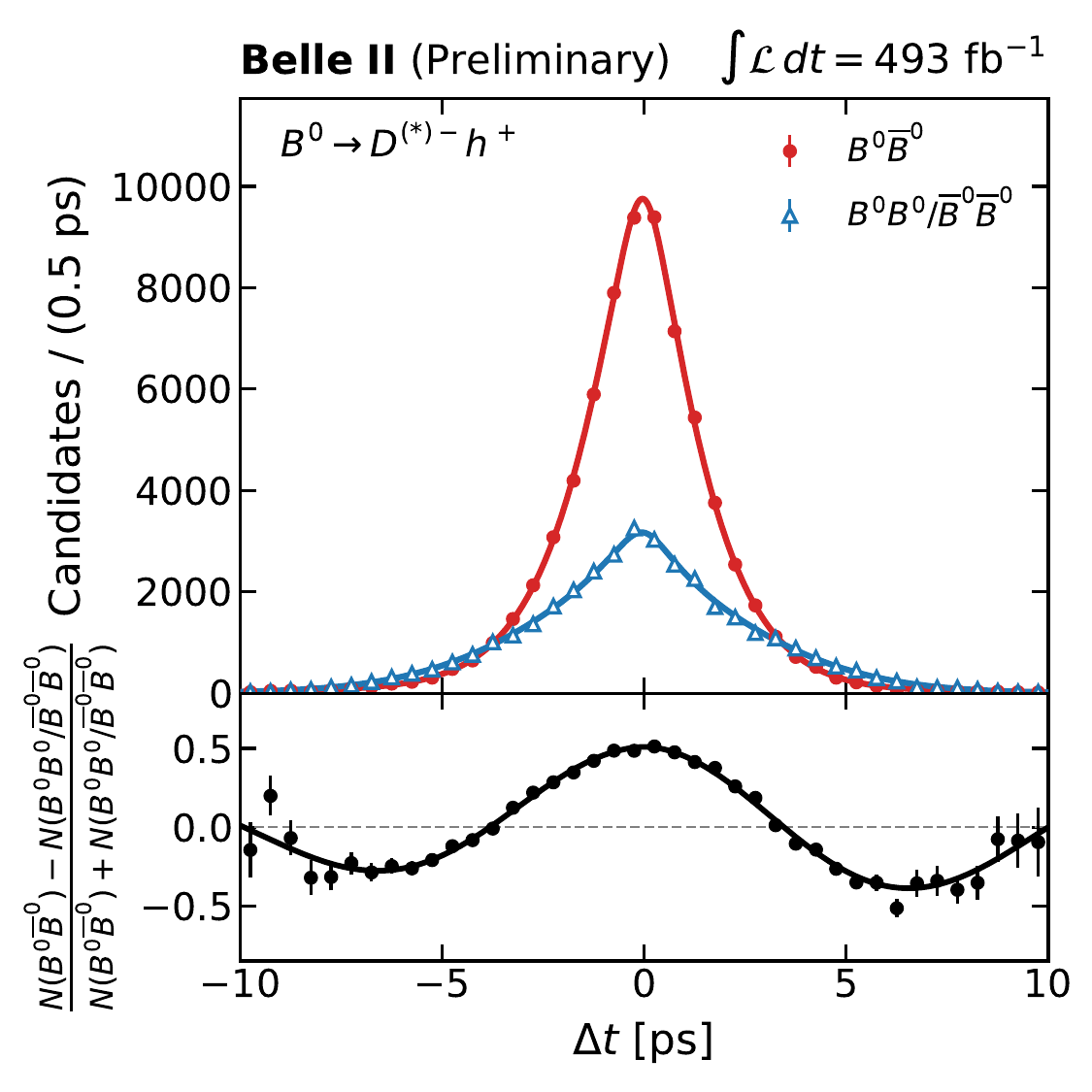}
            \put(25,70){ \color{black}{\bf \footnotesize (c) }}
        \end{overpic}
    \end{minipage}
    \begin{minipage}{0.44\linewidth}
        \raggedleft
        \begin{overpic}[width=0.88\textwidth]{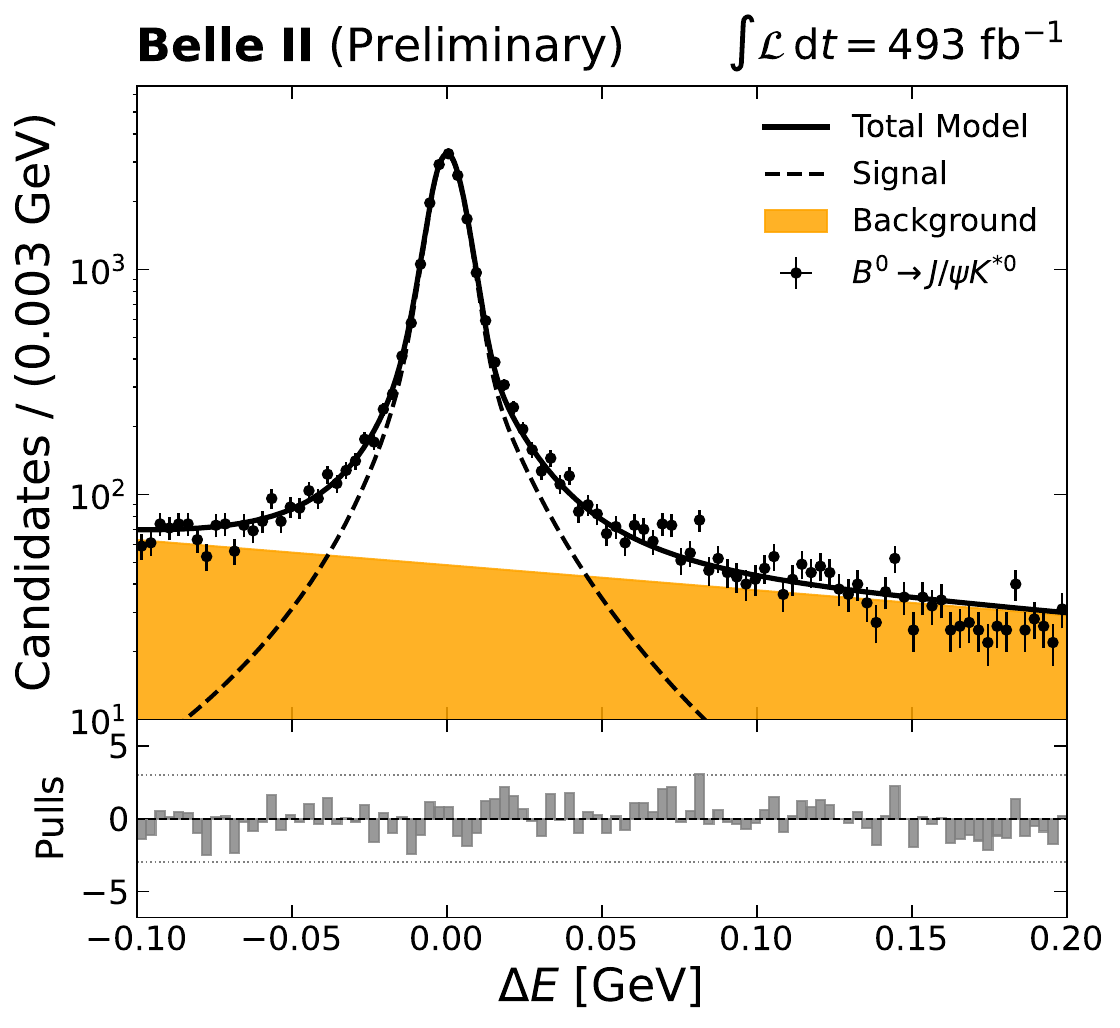}
            \put(15,70){ \color{black}{\bf \footnotesize (b) }}
        \end{overpic}
        
        \begin{overpic}[width=1.\linewidth]{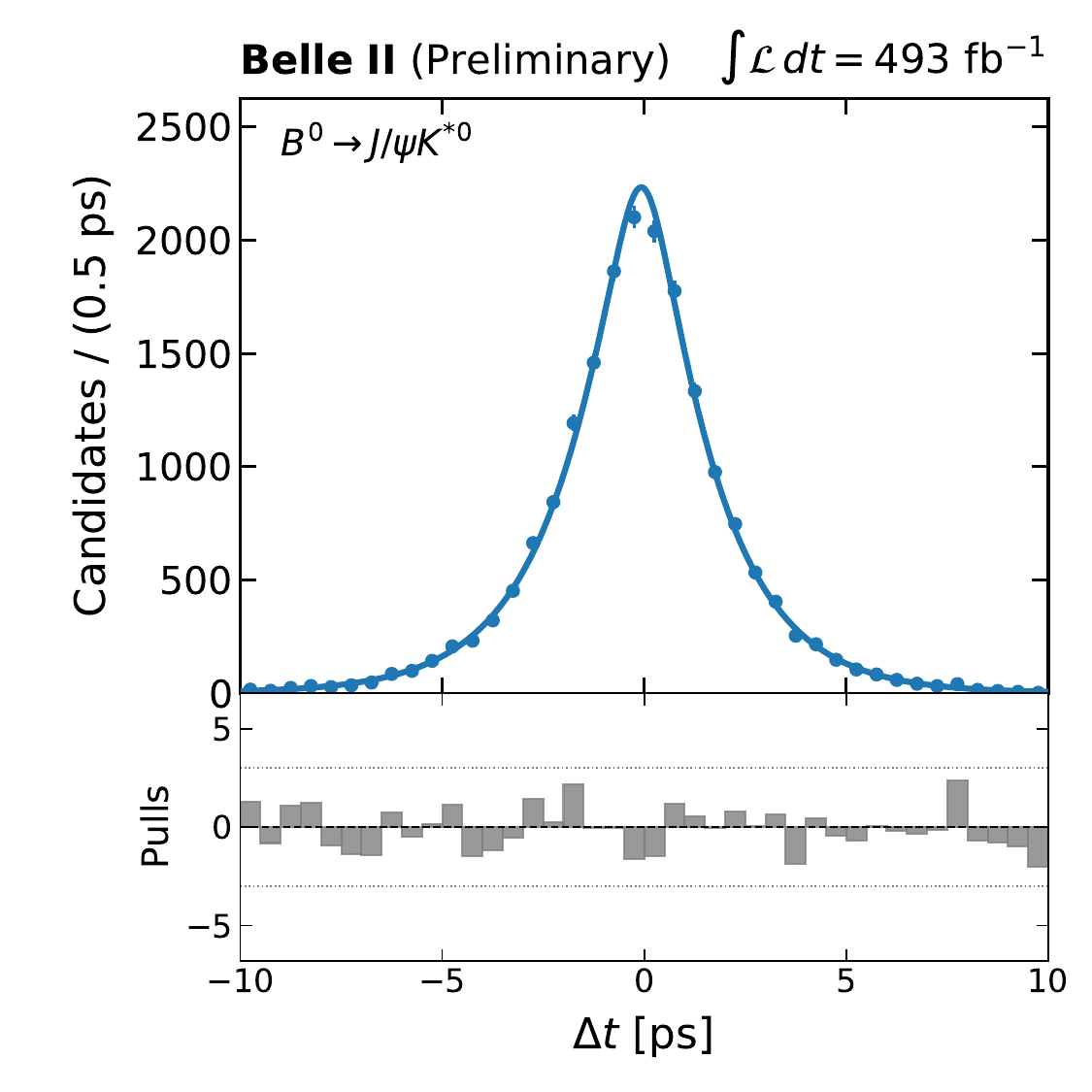}
            \put(25,70){ \color{black}{\bf \footnotesize (d) }}
        \end{overpic}

    \end{minipage}

    \caption{$\Delta E$ fits for (a) $\PBzero\to\PDoptstarminus\Phad$ and (b) $\PBzero\to\PJpsi\PKstarzero$,
    and fits to the background-subtracted $\Delta t$ distributions for
    (c) $\PBzero\to \PDoptstarminus\Phad$ and
    (d) $\PBzero\to \PJpsi\PKstarzero$.}
    \label{fig:calib}
\end{figure*}

 The signal and background yields are extracted from a simultaneous fit to the $\Delta E$ distribution  across the $7$ $r$ bins. 
The $\Delta E$ distribution summed over all $r$ bins is shown in Fig.~\ref{fig:calib}(a). As $B^0_{\rm sig}\to D^{(*)-}\Phad$ decays are reconstructed using a pion mass hypothesis for $h^+$, $B^0_{\rm sig}\to D^{(*)-}\pi^+$ events form a peak centered at $\Delta E=0$, while $B^0_{\rm sig}\to D^{(*)-}K^+$ events form a peak shifted to lower $\Delta E$ values.

Both $B^0_{\rm sig}\to D^{(*)-}\pi^+$ and 
$B^0_{\rm sig}\to D^{(*)-}K^+$ distributions are
modeled by a sum of left-sided and right-sided Crystal Ball functions~\cite{Skwarnicki:1986xj} with shared means. 
A common mean shift and width scale factor are free in the fit, while the radiative tail parameters are fixed to values obtained from simulation.
The $\Pquark\APquark$ $\Delta E$ distribution is modeled as an exponential function with free decay parameter. The $\PB\APB$ $\Delta E$ shape is fixed from simulation, and is modeled as a sum of a Gaussian and an exponential function.

In each bin of $r$, the $\PBzero\to \PDoptstarminus\Ppiplus$ signal and $\Pquark\APquark$ yields are free to vary.
The ratio of $B\bar B$ background to $\PBzero\to \PDoptstarminus\Ppiplus$ events is 
 constrained to be compatible with the value expected from simulation within a $20\%$ uncertainty. The ratio of $\PBzero\to \PDoptstarminus\PKplus$ to $\PBzero\to \PDoptstarminus\Ppiplus$ yields is
  the same in each $r$ bin, and is also free to vary.
The fitted signal yields are reported in Table~\ref{tab:signal_yields}.

We modify Eq.~(\ref{eq:dt_flav_perf}) to account for 
differences in the wrong-tag probabilities for \PBtag and \APBtag, by introducing $w_i(\PBzero) \equiv \wavg_i + \tfrac12\deltawi$ and $w_i(\APBzero) \equiv \wavgi - \tfrac12 \deltawi$ in each $r$ bin $i$, and reconstruction efficiency asymmetries for \PBsig and \PBtag, \asig and \atagi,
with $a_{x} \equiv [\varepsilon(\PBzerox) - \varepsilon(\APBzerox)] / [\varepsilon(\PBzerox) + \varepsilon(\APBzerox)]$, where $x$ indicates `tag' or `sig'. The corresponding unnormalized distribution is
\begin{alignat}{1}
    &\tilde{P}(\Delta t,\qsig,\qtag) = \nonumber\\
    &~(1 + \asig \qsig) \frac{e^{-\abs*{\Delta t} / \tau}}{8\tau}
    \big\{1 + \qtag [\atagi (1 - 2\wavgi) - \deltawi] \nonumber\\
    &~- \qsig \qtag
    \qty[1 - 2\wavgi + \atagi(\qtag - \deltawi)]
    \cos(\Delta m_{\Pdown} \Delta t) \big\}.
    \label{eq:MixingMain}
\end{alignat}
We determine \asig by fitting the $\Delta E$ distributions for \PBsig and \APBsig separately, using the same model as for their combined fit, without selection criteria on \PBtag to avoid a bias from using \PBtag information.
We obtain $a_{\rm sig}=-0.006\pm0.004$ for data with PXD and 
$a_{\rm sig}=-0.012\pm0.008$ for data without PXD.

The $\Delta E$ fit provides event-by-event signal fractions, from which sWeights are computed to obtain background-subtracted $\Delta t$ distributions~\cite{Pivk:2004ty}. 
For all samples in which sWeights are used, the correlations of $\Delta E$ with $\Delta t$ and $\sigma_{\Delta t}$ are verified to be negligible in simulation.

We determine $\Delta t$ from the distance between the \PBsig and 
\PBtag vertices along the boost direction, $\Delta \ell$, the 
boost parameters $\beta\gamma\approx0.28$ of the $\PUpsilonFourS$ system, and the boost parameter $\gamma^*\approx1.002$ of the \PBsig in the $\PUpsilonFourS$ frame,
\begin{equation}
    \Delta t = \frac{\Delta \ell}{\beta\gamma\gamma^*}.
\end{equation}
The measured $\Delta t$ differs from its true value, $\Delta t'$, due to the imperfect vertex resolution and the residual motion of the $B$ mesons in the 
$\PUpsilonFourS$ rest frame, i.e., 
\begin{equation}
    \Delta t=\Delta t'+\delta\Delta t+ 2\frac{\beta^*}{\beta}\bar t'\cos\theta^*,
    \label{eq:dtsmearing}
\end{equation}
where $\delta\Delta t$ describes the residual due to the vertex resolution, 
$\bar t'$ is the average decay time of the two $B$'s in each event, $\beta^*$ is the velocity of \PBsig in the center-of-mass frame,  and $\theta^*$ is the 
helicity angle between the beam and \PBsig in the center-of-mass frame.

The ratio $\beta^*/\beta$ is determined  from the energies of the beams as well as the known $B^0$ mass. Its average value is used in the $\Delta t$ fit.
The parameter $\cos\theta^*$ is determined from the momentum direction of $B^0_{\rm sig}$ and is used as a conditional parameter in the $\Delta t$ fit. 

We model the $\delta\Delta t$ distribution using the empirical function described in~Ref.~\cite{hadpaper}. It consists of a Gaussian core, and a tail part modeled as a broader Gaussian function with exponential tails on the left and right of the core. 
The uncertainty on the $\Delta t$ measurement, $\sigma_{\Delta t}$, is computed for each event. 
The means and widths of the Gaussian, as well as the slope parameters of the exponential tails, scale with $\sigma_{\Delta t}$.

The $\Delta t$ distribution, including resolution effects, is obtained
by substituting Eq.~(\ref{eq:dtsmearing}) into Eq.~(\ref{eq:MixingMain})
and integrating over $\delta\Delta t$ and $\bar t'$.
This distribution is fitted to the background-subtracted $\Delta t$ data
simultaneously in the seven bins of $r$, with $\cos\theta^*$ and
$\sigma_{\Delta t}$ treated as conditional observables.

The flavor-tagging parameters $\wavgi$, $\deltawi$ and $\atagi$ are free in the fit.
For the resolution model, the Gaussian widths and the tail-fraction normalization are free and shared across $r$ bins, while the Gaussian means are determined separately for the highest $r$ bin and the other bins.
The tail parameters are fixed to values obtained from simulation, while $\tau$ and $\Delta m_d$ are fixed to their known values~\cite{PDG}.
The fits are performed separately for the data with and without PXD, allowing the fit parameters to differ between the two samples.
The background-subtracted $\Delta t$ distribution with the fit superimposed is shown in Fig.~\ref{fig:calib}(c), summed over all $r$ bins, and combining data with and without PXD.
The effective tagging efficiency, $\varepsilon_{\rm eff}=\sum_i f_i(1-2\wavgi)^2$, where $f_i$ is the fraction of signal events in $r$ bin $i$, is $(38.4\pm0.4)\%$ for data with PXD and
$(35.1\pm0.9)\%$ for data without PXD. 
The uncertainties are statistical only.

\subsection{$\PBzero\rightarrow\PJpsi\PKstarzero$}

The decay $\PBzero\rightarrow\PJpsi\PK^{*0}$, with
$\PK^{*0}\rightarrow\PKplus\Ppiminus$, is used to calibrate the resolution
function for the $\PBzero\rightarrow\PJpsi\PKlongzero$ and
$\PBzero\rightarrow\PJpsi\PKshortzero(\Ppizero\Ppizero)$ channels.
To emulate the \PBsig vertex resolution of these modes, the $\PKplus$ and $\Ppiminus$ tracks from the $\PK^{*0}$ decay are excluded from the signal-side vertex fit, and the same IP constraints are used 
for both \PBsig and \PBtag.
The event selection closely follows that of the
$\PBzero\rightarrow\PJpsi\PKshortzero(\Ppiplus\Ppiminus)$ channel, with the
addition of a veto against $\PBplus\rightarrow\PJpsi\PKplus$ candidates. 

The signal yield in collision data is extracted with an extended
unbinned maximum-likelihood fit to the $\Delta E$ distribution, 
using the same fit shape parameterizations as for the $\PBzero\to \PJpsi\PKshortzero(\Ppiplus\Ppiminus)$ channel. The $\Delta E$ projection is shown in Fig.~\ref{fig:calib}(b).

We fit the untagged background-subtracted $\Delta t$ distribution to  
determine the resolution parameters,
\begin{equation}
    P(\Delta t)=\frac{e^{-|\Delta t|/\tau}}{2\tau},
\end{equation}
modified to account for the vertex resolution and the motion of the $\PB$
mesons in the $\PUpsilonFourS$ frame. The parameter $\sigma_{\Delta t}$ is a conditional observable in the fit. We integrate $\cos\theta^*$ over its known distribution, 
since its event-by-event value is unknown in the $\PBzero\to\PJpsi\PKlongzero$ case.

Due to the smaller size of the
$\PBzero\rightarrow\PJpsi\PKstarzero$ sample compared to the
$\PBzero\rightarrow\PDoptstarminus\Phad$ calibration sample, a reduced set of
resolution parameters is allowed to vary in the fit.
For the Gaussian means, only two common shifts,
one for the core and one for the tail, are fitted
across all $r$ bins.
The widths of the core and tail
Gaussian components are determined from data, while the remaining parameters are fixed to the values obtained
from the residual fit in simulation. For the data without PXD, the tail fraction
is also fixed to its simulated value. The resulting  $\Delta t$
fits to background-subtracted collision data are shown in Fig.~\ref{fig:calib}(d)
and the calibrated resolution
parameters are subsequently used in the time-dependent fits of the
$\PBzero\rightarrow\PJpsi\PKlongzero$ and
$\PBzero\rightarrow\PJpsi\PKshortzero(\Ppizero\Ppizero)$ channels.


\section{$\PBzero \to \Ppsi \PKzero$ decay-time fit}
\label{sec:dt_fit}

The decay-time fit is performed separately for the $\PBzero\to\PJpsi\PKshortzero$, $\PBzero\to\PpsiTwoS\PKshortzero$, and $\PBzero\to\PJpsi\PKlongzero$ channels, and simultaneously for all channels combined.

The $\Delta t$ distribution for the $\PBzero\to\Ppsi\PKzero$ modes
is obtained from Eq.~(\ref{eq:dt_cp_perf}) by substituting $S=-\eta\sin2\phi_1$, and accounting for the tagging asymmetries in each $r$ bin. 
The corresponding unnormalized distribution is
\begin{align}
\tilde{P}(\Delta t,\qtag)
&=
\frac{e^{-|\Delta t|/\tau}}{4\tau}
\Bigl\{
1+\qtag[\atagi(1-2\wavgi)-\deltawi]
\nonumber\\
&\quad+\qtag[1-2\wavgi+\atagi(\qtag-\deltawi)]
\nonumber\\
&\quad\times
\bigl[-\eta\sin2\phi_1\sin(\Delta m_{\Pdown}\Delta t)
\nonumber\\
&\quad-\CCP\cos(\Delta m_{\Pdown}\Delta t)
\bigr]\Bigr\}.
\label{eq:CPVMain}
\end{align}
The $\Delta t$ bias and resolution are incorporated as described in Sec.~\ref{sec:tag_reso}.
The $\Delta t$ distribution is conditional on $\sigma_{\Delta t}$ and we 
integrate $\cos\theta^*$ over its known distribution. 
All resolution and flavor tagging parameters are fixed to the values obtained from the $\PBzero\to\PDoptstarminus\Phad$ and $\PBzero\to \PJpsi\PKstarzero$ fits, and $\Delta m_d$ and $\tau$ are fixed to their known values~\cite{PDG}.
The only free parameters in the  $\PBzero\to\Ppsi\PKzero$ $\Delta t$ fits are \stwob and \CCP. 

From the $\Delta E$ fits of the 
$\PBzero\to\PJpsi(\Pleptonplus\Pleptonminus)\PKshortzero(\Ppiplus\Ppiminus)$, 
$\PBzero\to\PpsiTwoS(\Pleptonplus\Pleptonminus)\PKshortzero(\Ppiplus\Ppiminus)$
and $\PBzero\to\PpsiTwoS(\PJpsi\Ppiplus\Ppiminus)\PKshortzero(\Ppiplus\Ppiminus)$
modes, we compute sWeights to subtract the remaining background and set $\eta=-1$.
For the $\PBzero\to\PpsiTwoS(\PJpsi\Ppiplus\Ppiminus)\PKshortzero(\Ppiplus\Ppiminus)$ mode, we account for the remaining peaking background by adding a component with $\SCP=\CCP=0$ representing $1.6\%$
of the signal.

For the $\PBzero\to\PJpsi\PKlongzero$ and
$\PBzero\to\PJpsi\PKshortzero(\Ppizero\Ppizero)$ modes, the effective
\CP eigenvalue of the background depends on \DeltaEKL and $M_{\rm bc}$, preventing the use of sWeights.
Instead, the $\Delta t$ fit is performed using events satisfying $M_{\rm bc}>5.27\,\si{GeV}$ for $\PBzero\to\PJpsi\PKshortzero(\Ppizero\Ppizero)$ and $\Delta E_{B}<0.01\,\si{GeV}$ for $\PBzero\to\PJpsi\PKlongzero$.
Simulation shows that the remaining \CP-violating background is well described by the same resolution function and flavor-tagging parameters as the signal.
This contribution is incorporated by replacing $\eta$ in Eq.~(\ref{eq:CPVMain}) with $\eta_{\rm eff}$, accounting for the admixture of \CP-violating backgrounds with different \CP eigenvalues.

The remaining backgrounds are assumed to be \CP conserving, and their $\Delta t$ distribution is described by the empirical function
\begin{equation}
\begin{split}
f(\Delta t,\qtag;\sigma_{\Delta t}) &=
\frac{1}{2}\left(1+\qtag a_{\rm bkg}\right) \\
&\times
\left[
(1-f_p)\frac{e^{-|\Delta t|/\taueff}}{2\tau_{\rm eff}}
+ f_p\,\delta
\right] \\
&\otimes
G(\Delta t, m\,\sigma_{\Delta t}, s\,\sigma_{\Delta t}) \; ,
\end{split}
\end{equation}
where $a_{\rm bkg}$ is a possible detector asymmetry,
$\taueff$ is an effective lifetime,
$f_p$ is the fraction of prompt events, 
$\delta$ is the Dirac $\delta$ function,
and $G(x,\mu,\sigma)$ is the Gaussian function with mean $\mu$ and width $\sigma$.
The parameters $m$ and $s$ scale the Gaussian mean and width  with $\sigma_{\Delta t}$.
These parameters are extracted using fits to sideband data.
For $\PBzero\to\PJpsi\PKshortzero(\Ppizero\Ppizero)$, we fit 
the $\Delta t$ distribution of 
events in the low $M_{\rm bc}$ region,
fixing $a_{\rm bkg}=0$.
For $\PBzero\to\PJpsi\PKlongzero$, the $\Delta t$ shape of backgrounds with fake $\PJpsi$ candidates is determined from the $m(\Pleptonplus\Pleptonminus)$ sideband, while that of backgrounds containing a true $\PJpsi$ is determined from the $\DeltaEKL$ sideband.
All background shape parameters are then fixed in the $\Delta t$ fit 
in the signal region. 

The fit strategy is validated using ensembles of pseudo-experiments and fully simulated $\PB\to\PJpsi X$ events. Small remaining biases on  \stwob and \CCP are assigned as systematic uncertainties.
As a cross-check of the resolution model, we repeat the fit with $\tau$ left free while randomizing the \qtag values and fixing $\SCP=\CCP=0$. We obtain $\tau=1.485\pm0.015~\si{ps}$, where the uncertainty includes the finite size of the signal sample, the sideband samples, and the calibration samples used to determine the resolution-function parameters.
The result is consistent with the world-average value at the approximately $2\sigma$ level.

\begin{figure}
    \centering
    
    \begin{overpic}[width=0.99\linewidth]{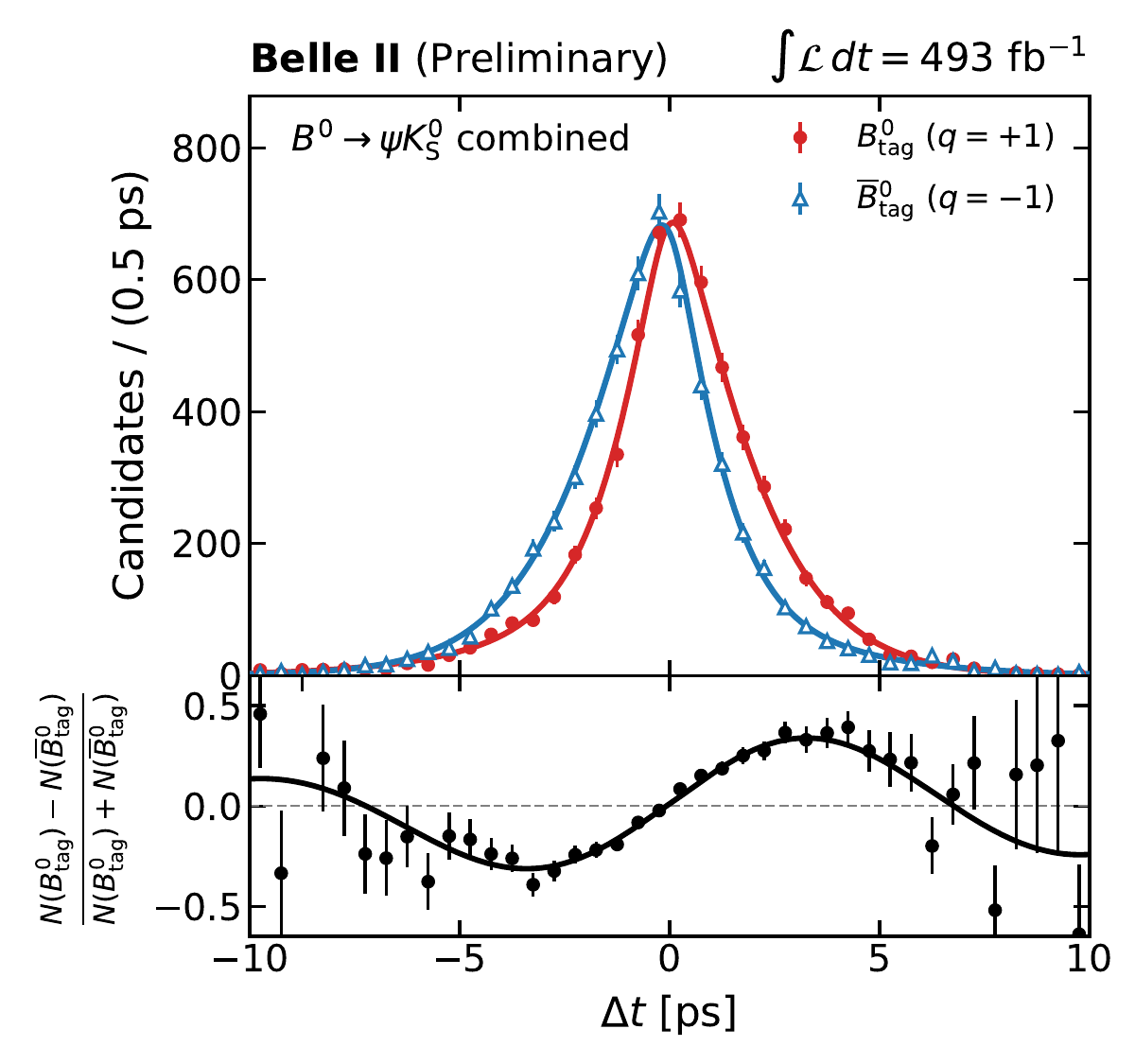}
    \end{overpic}
    
    \begin{overpic}[width=0.99\linewidth]{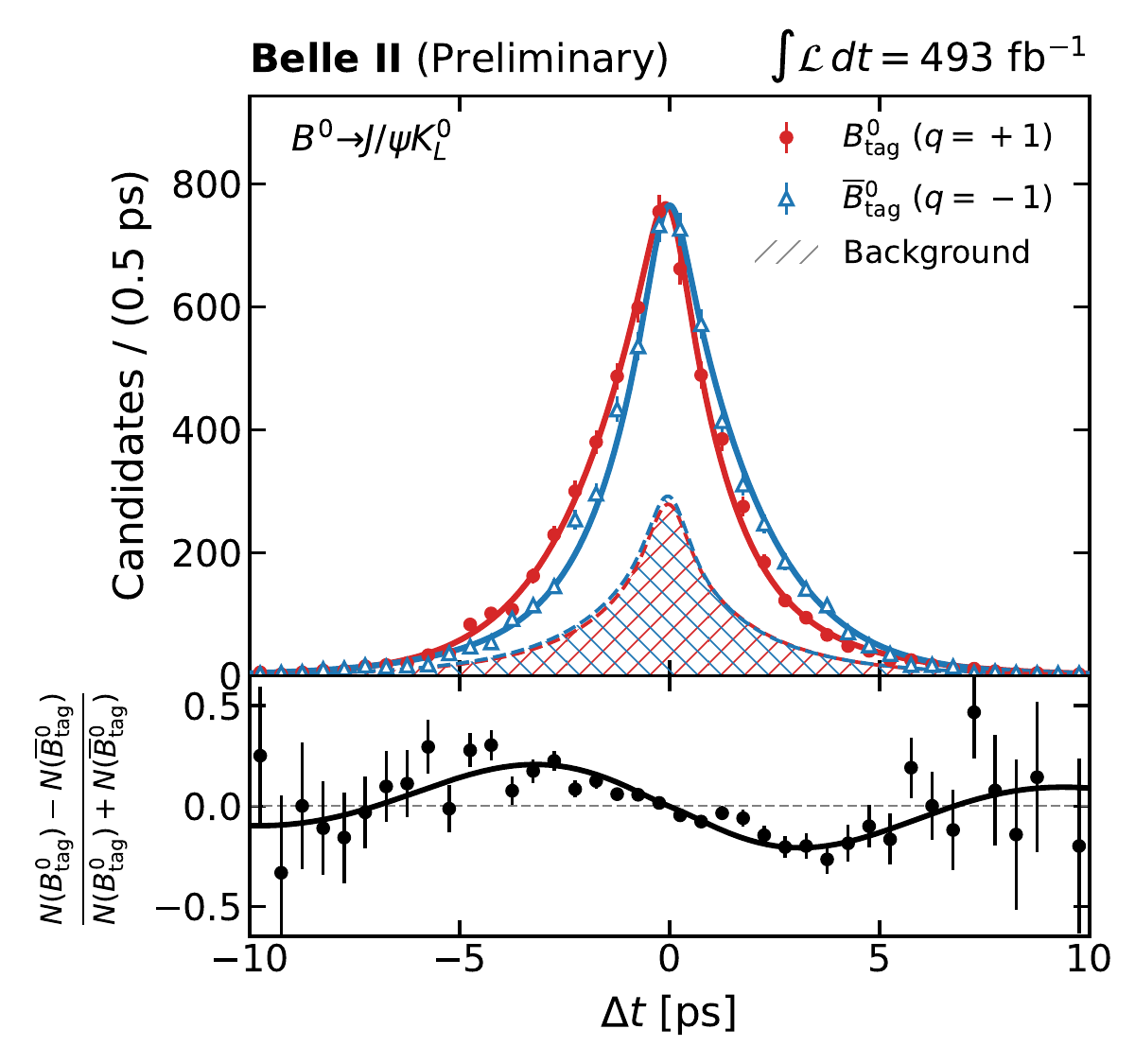}
    \end{overpic}

    \caption{Projections of the $\Delta t$ distributions of the simultaneous fit to \stwob and \CCP for (top) background-subtracted \CP-odd $\PBzero\to \Ppsi\PKshortzero$ modes  and (bottom) \CP-even $\PBzero\to\PJpsi\PKlongzero$, including the background contribution. }
    \label{fig:cp_fit}
\end{figure}

The fit results are inspected in stages. 
We first examine the fit
projections, statistical uncertainties, and consistency among decay modes while keeping the central values of \stwob and \CCP hidden. The $\PBzero\to\PJpsi\PKlongzero$ sample is also split into $\PKlongzero$ cluster categories (ECL, KLM, and combined ECL+KLM clusters) and the fitted values are found to be statistically consistent with each other.
At this stage, the fitted \stwob values for the $\PBzero\to\PJpsi\PKlongzero$ and $\PBzero\to\PJpsi\PKshortzero$ modes differ by approximately $2.7$ times the combined statistical uncertainty on their difference.
This motivated additional cross-checks resulting in three refinements to the analysis.
First, in the $\PBzero\to\PJpsi\PKshortzero X$ control-sample fit used to calibrate the simulated background composition, the $\PB\to\PJpsi\PKstar$ contribution relative to $\PBzero\to\PJpsi\PKshortzero$ is  fixed to the expectation from simulation, accounting for the measured branching fractions.
This choice is supported by a cross-check using
explicitly reconstructed
$\PBzero\to\PJpsi\PKstarzero(K^+\pi^-)$ decays.
In addition, acceptance effects are included in the evaluation of $\eta_{\rm eff}$ for $\PBzero\to\PJpsi\PKstarzero(\PKzero\Ppizero)$ backgrounds, and the requirement $E^*_{\PJpsi}>3.4\,\si{GeV}$ is introduced to suppress $\PB\to\PJpsi K^{**}$ backgrounds, 
the resonance structure of which is not accurately simulated. 
These changes reduce the difference to $2.1$ times the statistical uncertainty.
The fitted values of \stwob and \CCP are reported in Table~\ref{tab:cp_fit_result}, and the corresponding fit projections are shown in Fig.~\ref{fig:cp_fit}.

\begin{table}[]
    \centering
    \caption{Fitted values of \stwob and \CCP for each mode and for the simultaneous fit for all modes. The uncertainties are statistical only. The last column shows statistical correlations of \stwob and \CCP.}
    \renewcommand{\arraystretch}{1.2}
    \begin{tabular}{c c c c}
        \hline
        \hline
        Decay mode & \stwob & \CCP & Stat. corr. \\
        \hline
        $\PBzero\to \PJpsi\PKshortzero$  & $0.755\pm 0.028$  & $-0.021\pm 0.021$ & $+6\%$ \\
        $\PBzero\to \PJpsi\PKlongzero$ & $0.643\pm 0.047$  & $\phantom{-}0.042\pm 0.025$  & $-1\%$ \\
        $\PBzero\to \PpsiTwoS \PKshortzero$ & $0.812\pm 0.074$  & $\phantom{-}0.007\pm 0.058$ & $-7\%$ \\
        \hline
        Combined & $0.735\pm 0.023$  & $\phantom{-}0.004\pm 0.016$  & $<1\%$ \\
        \hline
        \hline
    \end{tabular}
    \label{tab:cp_fit_result}
\end{table}

\section{Statistical and systematic uncertainties}
\label{sec:systematics}

\begin{table*}[tb]
    \centering

    \caption{Summary of all uncertainties.}
    \label{tab:systematics_summary}

\begin{tabular}{l r | r r r r}
    \hline\hline
     & & \rotatebox{90}{$\PJpsi\PKshortzero$} & \rotatebox{90}{$\PpsiTwoS\PKshortzero$} & \rotatebox{90}{$\PJpsi \PKlongzero$} & \rotatebox{90}{All} \\
    \hline
    Statistical uncertainty & \stwob & $0.028$ & $0.074$ & $0.047$ & $0.023$ \\
     & \CCP & $0.021$ & $0.058$ & $0.025$ & $0.016$ \\[0.5em]

    Portability and  & $\,\stwob\,$ & $0.004$ & $0.005$ & $0.010$ & $0.006$ \\
    model bias & $\,\CCP\,$ & $0.003$ & $0.003$ & $0.002$ & $0.003$ \\[0.5em]

    Resolution function & $\,\stwob\,$ & $0.001$ & $0.001$ & $0.004$ & $0.002$ \\
    fixed parameters & $\,\CCP\,$ & $0.001$ & $0.001$ & $0.002$ & $0.001$ \\[0.5em]

    Calibration sample size & $\,\stwob\,$ & $0.005$ & $0.005$ & $0.008$ & $0.006$ \\
    and background subtr. & $\,\CCP\,$ & $0.006$ & $0.006$ & $0.007$ & $0.007$ \\[0.5em]

    Tag-side interference & $\,\stwob\,$ & $0.004$ & $0.004$ & $0.005$ & $0.004$ \\
     & $\,\CCP\,$ & $0.032$ & $0.032$ & $0.025$ & $0.008$ \\[0.5em]

    Detector alignment & $\,\stwob\,$ & $<0.001$ & $<0.001$ & $0.001$ & $<0.001$ \\
    and beam spot & $\,\CCP\,$ & $0.003$ & $0.004$ & $0.001$ & $0.002$ \\[0.5em]

    Physics parameters & $\,\stwob\,$ & $0.004$ & $0.004$ & $\phantom{<}0.004$ & $0.003$ \\
     & $\,\CCP\,$ & $<0.001$ & $<0.001$ & $0.002$ & $<0.001$ \\[0.5em]

    Background fractions & $\,\stwob\,$ & $<0.001$ & $0.017$ & $0.025$ & $0.006$ \\
    and CPV & $\,\CCP\,$ & $<0.001$ & $0.002$ & $0.012$ & $0.004$ \\[0.5em]

    \hline
    Combined systematic & $\,\stwob\,$ & $0.009$ & $0.019$ & $0.029$ & $0.011$ \\
     & $\,\CCP\,$ & $0.033$ & $0.033$ & $0.029$ & $0.012$ \\
    \hline\hline
\end{tabular}
    
\end{table*}

Table~\ref{tab:systematics_summary} lists the statistical and systematic uncertainties 
for \stwob and \CCP using 
$\PBzero\to \PJpsi\PKshortzero$,
$\PBzero\to \PpsiTwoS\PKshortzero$,
$\PBzero\to \PJpsi\PKlongzero$
and their combination. 

The statistical uncertainties on \stwob and \CCP are determined by
bootstrapping, i.e., resampling, the data and repeating 
the signal extraction and decay-time fits.
This procedure naturally includes the statistical uncertainty from the
signal extraction.

Possible biases related to the fit model and to differences between the calibration and signal modes are evaluated using large simulated samples and pseudo-experiments.
The full fit procedure, including the signal extraction and \CP fit, is repeated on pseudo-experiments generated from the nominal PDF model. 
For each signal and background component, the $\sigma_{\Delta t}$ distribution is sampled from a histogram obtained from simulation. 
The larger of the observed bias or its statistical uncertainty is assigned as a systematic uncertainty due to fit-procedure and Punzi biases~\cite{Punzi:2003wze}.
In addition, 500 bootstrap samples are constructed from fully simulated signal events, each with the same size as the corresponding data sample. All decay-time fits, including the determination of the flavor-tagging and resolution parameters, are repeated for each sample.
The differences between the mean fitted values of \stwob and \CCP and their generated values are assigned as systematic uncertainties.
This accounts both for possible biases due to imperfections in the $\Delta t$ shape parameterization and shape differences between the calibration and $\PBzero\to \Ppsi\PKzero$ modes.



Uncertainties on $\Delta t$-fit shape parameters also propagate to  \stwob and \CCP.
The $\Delta t$ fits to the calibration and $\PBzero\to \psi\PKzero$ modes are repeated with parameters normally fixed in the resolution model allowed to vary one at a time. The resulting changes to  \stwob and \CCP, added in quadrature, are taken as systematic uncertainties.

To propagate the statistical uncertainty arising from the calibration sample size, we generate $1000$ bootstrap replicas of the
$\PBzero\to\PDoptstarminus\Ppiplus$ and
$\PBzero\to\PJpsi\PKstarzero$ data samples, repeating the signal extraction and decay-time fits for
each replica.
The resulting $1000$ sets of calibration parameters are then used in the
$\PBzero\to\Ppsi\PKzero$ fit, and the standard deviations of the
fitted \stwob and \CCP values are assigned as the corresponding systematic
uncertainties.
The uncertainty associated with the background subtraction in the
calibration samples is evaluated using \SI{2}{ab^{-1}} of simulated data.
The complete calibration procedure is performed using either pure signal
events or signal-plus-background events with the background subtracted
using sWeights.
The resulting differences in \stwob and \CCP are assigned as systematic
uncertainties.

Equation~(\ref{eq:CPVMain}) does not account for \CP violation in
$\PBtag$ decays arising from tag-side interference (TSI)~\cite{Long:2003wq}.
To estimate the corresponding systematic uncertainty, we generate
pseudo-experiments including TSI using the parameters measured in Ref.~\cite{Belle:2012paq}, and fit them with the nominal
model.
The resulting biases on \stwob and \CCP are assigned as systematic
uncertainties.
The TSI contribution affects \CP-even and \CP-odd final states with
opposite sign.
The simultaneous fit to the
$\PBzero\to\Ppsi\PKshortzero$ 
and $\PBzero\to\PJpsi\PKlongzero$ 
channels hence leads to a partial cancellation
of this uncertainty.

The effect of tracking-detector misalignment is evaluated using simulated events reconstructed under a conservative misalignment scenario~\cite{Bilka:2021chep}.
The corresponding changes in \stwob and \CCP are assigned as systematic uncertainties.
The IP position is determined from $\APelectron\Pelectron\to\APmuon\Pmuon$ events in 30-minute intervals.
Its uncertainty is propagated by repeating the fits with the IP position and shape parameters varied within their uncertainties.
The resulting shifts in \stwob and \CCP are taken as systematic uncertainties.

We also repeat the fits with $\tau$ and $\Delta m_{\Pdown}$ varied by their known uncertainties~\cite{PDG} and take the resulting changes, added in quadrature, as systematic uncertainties.
The nominal fit fixes $\Delta\Gamma$, the decay width difference between the $B$ mass eigenstates, to zero. Its uncertainty is evaluated
from pseudo-experiments generated using the average value of
$\Delta\Gamma$ varied within its measured uncertainty~\cite{PDG} and fitted with the nominal model.
For each of \stwob and \CCP, the larger of the two shifts obtained
from the upward and downward variations of $\Delta\Gamma$ is added
in quadrature with the variations from $\tau$ and $\Delta m_{\Pdown}$
and assigned as the corresponding systematic uncertainty. 

For the $\PBzero\to\PJpsi\PKshortzero(\Ppizero\Ppizero)$
and $\PBzero\to\PpsiTwoS(\PJpsi\Ppiplus\Ppiminus)\PKshortzero$
channels, the peaking-background fractions and their effective \CP
eigenvalues are fixed from simulation. The background fractions are
varied by $\pm50\%$. For the
$\PBzero\to\PpsiTwoS(\PJpsi\Ppiplus\Ppiminus)\PKshortzero$
backgrounds assumed to be \CP conserving, we additionally assign
effective \CP eigenvalues of $\pm1$. The resulting changes in \stwob and
\CCP are assigned as systematic uncertainties. 
The statistical
uncertainties of the background $\Delta t$ parameters for the
$\PBzero\to\PJpsi\PKshortzero(\Ppizero\Ppizero)$ mode are also
propagated to \stwob and \CCP.

For the $\PBzero\to\PJpsi\PKlongzero$ mode, several uncertainties
associated with the background composition are considered.
A \PKlongzero-momentum-dependent reconstruction efficiency changes the relative
signal and background efficiencies, and hence the effective \CP
eigenvalue entering the decay-time fit.
We therefore reweight simulated events using momentum-dependent efficiency corrections obtained from a preliminary study of $\APelectron\Pelectron\to X_s^0\PKlongzero$ events.
The hadronic system $X_s^0$, containing an odd number of charged kaons, is fully reconstructed, allowing the \PKlongzero momentum to be inferred from the recoil and its reconstruction efficiency to be compared between data and simulation.
The \DeltaEKL and decay-time fits are repeated with the reweighted templates, and the resulting shifts in \stwob and \CCP are assigned as systematic uncertainties.

The uncertainty in the background-composition corrections determined from the
$\PBzero\to\PJpsi\PKshortzero$ control sample is evaluated by varying the
correction factors according to their fitted covariance matrix and repeating
the \DeltaEKL and decay-time fits.
As an alternative, the simulated branching fractions are fixed to their world-average values, the rate of backgrounds with uncorrelated \PKlongzero is fixed to the expectation from simulation, and the remaining discrepancy with data is assigned to the poorly known high-mass $K^{**}$ component. 
The resulting variation of the fitted \CP-violation parameters is assigned as an additional systematic uncertainty.

We also probe possible \CP violation in high-mass $K^{**}$ backgrounds
by assigning maximal asymmetries.
Possible mismodeling of the signal \DeltaEKL shape is assessed
using an alternative model consisting of a sum of two Crystal Ball functions calibrated on data.
Finally, the statistical uncertainties of the background $\Delta t$ parameters are propagated to \stwob and \CCP, and differences in the background $\Delta t$ distributions between the \DeltaEKL signal and sideband regions observed in simulation are included as an additional systematic uncertainty.

\section{Summary}
\label{sec:summary}

We have measured the time-dependent \CP-violation parameters in
$\PBzero\to\Ppsi\PKzero$ decays using a Belle~II data sample
collected at the $\PUpsilonFourS$ resonance and corresponding to \SI{493}{fb^{-1}}.
The analysis combines the
$\PJpsi\PKshortzero$, $\PpsiTwoS\PKshortzero$, and
$\PJpsi\PKlongzero$ decay modes in a simultaneous fit, with the flavor
tagging and decay-time resolution calibrated using
$\PBzero\to\PDoptstarminus\Phad$ and $\PBzero\to \PJpsi\PKstarzero$ decays.

This measurement supersedes our previous determination of the
time-dependent \CP-violation parameters in
$\PBzero\to\PJpsi\PKshortzero$ decays~\cite{Belle-II:2024lwr}.
Compared to that analysis, it additionally includes the
$\PBzero\to\PJpsi\PKshortzero(\Ppizero\Ppizero)$,
$\PBzero\to\PJpsi\PKlongzero$, and
$\PBzero\to\PpsiTwoS\PKshortzero$ channels, resulting in a
substantial improvement in the statistical precision.

The measured values of the mixing-induced and direct \CP-violation
parameters are
\begin{align*}
\stwob &= 0.735 \pm 0.023 \,(\mathrm{stat}) \pm 0.011 \,(\mathrm{syst}),\\
C &= 0.004 \pm 0.016 \,(\mathrm{stat}) \pm 0.012\,(\mathrm{syst}).
\end{align*}
The correlation coefficient of the systematic 
uncertainties is $-38\%$, and that of the statistical uncertainties is negligible. 

The results are consistent with previous measurements and with the predictions of the Standard Model. 
The inclusion of both \CP-even and \CP-odd final states reduces the systematic uncertainty associated with tag-side interference on \CCP.
This result matches the precision of the final Belle measurement and brings the combined Belle and Belle~II precision on \stwob to a level comparable to that of individual measurements at the LHC.

\subsection*{Data availability} 

The full Belle~II data are not publicly available. The collaboration will consider requests for access to the data used for this measurement.


\appendix

%% file: acknowledgements-b2.tex
This work, based on data collected using the Belle II detector, which was built and commissioned prior to March 2019,
was supported by
Higher Education and Science Committee of the Republic of Armenia Grant No.~23LCG-1C011;
Australian Research Council and Research Grants
No.~DP200101792, 
No.~DP210101900, 
No.~DP210102831, 
No.~DE220100462, 
No.~LE210100098, 
and
No.~LE230100085; 
Austrian Federal Ministry of Education, Science and Research,
Austrian Science Fund (FWF) Grants
DOI:~10.55776/P34529,
DOI:~10.55776/J4731,
DOI:~10.55776/J4625,
DOI:~10.55776/M3153,
and
DOI:~10.55776/PAT1836324,
and
Horizon 2020 ERC Starting Grant No.~947006 ``InterLeptons'';
Natural Sciences and Engineering Research Council of Canada, Digital Research Alliance of Canada, and Canada Foundation for Innovation;
National Key R\&D Program of China under Contract No.~2024YFA1610503,
and
No.~2024YFA1610504
National Natural Science Foundation of China and Research Grants
No.~11575017,
No.~11761141009,
No.~11705209,
No.~11975076,
No.~12135005,
No.~12150004,
No.~12161141008,
No.~12405099,
No.~12475093,
and
No.~12175041,
and Shandong Provincial Natural Science Foundation Project~ZR2022JQ02;
the Czech Science Foundation Grant No. 22-18469S,  Regional funds of EU/MEYS: OPJAK
FORTE CZ.02.01.01/00/22\_008/0004632 
and
Charles University Grant Agency project No. 246122;
European Research Council, Seventh Framework PIEF-GA-2013-622527,
Horizon 2020 ERC-Advanced Grants No.~267104 and No.~884719,
Horizon 2020 ERC-Consolidator Grant No.~819127,
Horizon 2020 Marie Sklodowska-Curie Grant Agreement No.~700525 ``NIOBE''
and
No.~101026516,
and
Horizon Europe Marie Sklodowska-Curie Staff Exchange project JENNIFER3 Grant Agreement No.~101183137 (European grants);
L’Institut National de Physique Nucl\'eaire et de Physique des
Particules (IN2P3) du CNRS under Project Identification No.
CNRS-IN2P3-14-PP-033
and L’Agence Nationale de la Recherche (ANR) under Grant No. ANR-23-CE31-
0018 and ANR-25-CE31-1333 (France);
BMFTR, DFG, HGF, MPG, and AvH Foundation (Germany);
Department of Atomic Energy under Project Identification No.~RTI 4002,
Department of Science and Technology,
and
UPES SEED funding programs
No.~UPES/R\&D-SEED-INFRA/17052023/01 and
No.~UPES/R\&D-SOE/20062022/06 (India);
Israel Science Foundation Grant No.~2476/17,
U.S.-Israel Binational Science Foundation Grant No.~2016113, and
Israel Ministry of Science Grant No.~3-16543;
Istituto Nazionale di Fisica Nucleare and the Research Grants BELLE2,
and
the ICSC – Centro Nazionale di Ricerca in High Performance Computing, Big Data and Quantum Computing, funded by European Union – NextGenerationEU;
Japan Society for the Promotion of Science, Grant-in-Aid for Scientific Research Grants
No.~16H03993,
No.~16H06492,
No.~16K05323,
No.~17H01133,
No.~17H05405,
No.~18K03621,
No.~18H03710,
No.~18H05226,
No.~19H00682, 
No.~20H05850,
No.~20H05858,
No.~22H00144,
No.~22K14056,
No.~22K21347,
No.~23H05433,
No.~26220706,
No.~26400255,
and
No.~26H02056,
and
the Ministry of Education, Culture, Sports, Science, and Technology (MEXT) of Japan;  
National Research Foundation (NRF) of Korea Grants
No.~2021R1-F1A-1064008,
No.~2022R1-A2C-1003993,
No.~RS-2018-NR031074,
No.~RS-2021-NR060129,
No.~RS-2024-00354342,
No.~RS-2025-02219521,
No.~RS-2026-25471491,
No.~RS-2026-25480677,
and
No.~RS-2026-25486791,
Radiation Science Research Institute,
Foreign Large-Size Research Facility Application Supporting project,
the Global Science Experimental Data Hub Center, the Korea Institute of Science and
Technology Information (K26L1M2C3)
and
KREONET/GLORIAD;
Universiti Malaya RU grant, Akademi Sains Malaysia, and Ministry of Education Malaysia;
Frontiers of Science Program Contracts
No.~FOINS-296,
No.~CB-221329,
No.~CB-236394,
No.~CB-254409,
and
No.~CB-180023, and SEP-CINVESTAV Research Grant No.~237 (Mexico);
the Polish Ministry of Science and Higher Education and the National Science Center;
the Ministry of Science and Higher Education of the Russian Federation
and
the HSE University Basic Research Program, Moscow;
University of Tabuk Research Grants
No.~S-0256-1438 and No.~S-0280-1439 (Saudi Arabia);
Slovenian Research Agency and Research Grants
No.~J1-50010
and
No.~P1-0135;
Basque Government through grant IT1977-26,Ikerbasque, Basque Foundation for Science,
State Agency for Research of the Spanish Ministry of Science, Innovation and Universities (MICIU/AEI) through
Grants No. PID2022-136510NB-C33, PID2025-174203NB-I00, and the Severo Ochoa project CEX2023-001292-S,
State Secretariat for  Telecommunications and Digital Infrastructure with reference TSI-069100-2023-0012, Spain;
The Knut and Alice Wallenberg Foundation (Sweden), Contracts No.~2021.0174, No.~2021.0299, and No.~2023.0315;
National Science and Technology Council,
and
Ministry of Education (Taiwan);
Thailand Center of Excellence in Physics;
TUBITAK ULAKBIM (Turkey);
the Science and Technology Facilities Council and the Royal Society of
the United Kingdom;
National Research Foundation of Ukraine, Project No.~2020.02/0257,
and
Ministry of Education and Science of Ukraine;
the U.S. National Science Foundation and Research Grants
No.~PHY-1913789 
and
No.~PHY-2412002, 
and the U.S. Department of Energy and Research Awards
No.~DE-AC06-76RLO1830, 
No.~DE-SC0007983, 
No.~DE-SC0009824, 
No.~DE-SC0009973, 
No.~DE-SC0010007, 
No.~DE-SC0010073, 
No.~DE-SC0010118, 
No.~DE-SC0010504, 
No.~DE-SC0011784, 
No.~DE-SC0012704, 
No.~DE-SC0019230, 
No.~DE-SC0026613, 
No.~DE-SC0026215, 
No.~DE-SC0022350, 
No.~DE-SC0023470; 
and
the Vietnam Academy of Science and Technology (VAST) under Grant
No.~DL0000.05/26-27.

These acknowledgements are not to be interpreted as an endorsement of any statement made
by any of our institutes, funding agencies, governments, or their representatives.

We thank the SuperKEKB team for delivering high-luminosity collisions;
the KEK cryogenics group for the efficient operation of the detector solenoid magnet and IBBelle on site;
the KEK Computing Research Center for on-site computing support; the NII for SINET6 network support;
and the raw-data centers hosted by BNL, DESY, GridKa, IN2P3, INFN, 
and the University of Victoria.